\documentclass[a4paper,11pt]{article}
\pdfoutput=1
\usepackage{jheppub}
\usepackage[T1]{fontenc}
\usepackage[utf8]{inputenc}
\usepackage{lmodern}
\usepackage{bm}
\usepackage{booktabs}
\usepackage{cleveref}
\usepackage{accents}
\usepackage{xcolor}
\usepackage{comment}
\usepackage{multicol}
\usepackage{tikz}
\usetikzlibrary{matrix,fit,calc,shapes.geometric,shapes.misc,arrows.meta}
\usepackage{soul}

\newcommand{\vev}[1]{\left\langle #1 \right\rangle}
\newcommand{\order}[1]{\mathcal{O}\!\left(#1\right)}
\newcommand{\F}{\mathcal{F}}

\newcommand{\D}{\mathcal{D}}

\newcommand{\olH}{\overline{H}}
\newcommand{\olh}{\overline{h}}
\newcommand{\olq}{\overline{q}}

\newcommand{\ula}{\underline{a}}
\newcommand{\ulb}{\underline{b}}

\newcommand{\ull}{\underline{l}}
\newcommand{\ulm}{\underline{m}}

\newcommand{\ulalpha}{\underline{\alpha}}
\newcommand{\myunderline}[1]{%
  \underline{\smash[b]{#1}}%
}
\newcommand{\ulbeta}{\myunderline{\beta}}

\newcommand{\ulgamma}{\underline{\gamma}}
\newcommand{\uldelta}{\underline{\delta}}
\newcommand{\ulmu}{\underline{\mu}}
\newcommand{\ulnu}{\underline{\nu}}

\newcommand{\ulA}{\underline{A}}
\newcommand{\ulB}{\underline{B}}
\newcommand{\ulC}{\underline{C}}
\newcommand{\ulD}{\underline{D}}
\newcommand{\ulI}{\underline{I}}
\newcommand{\ulJ}{\underline{J}}

\title{Love numbers of the AdS soliton and corrections to the confinement/deconfinement phase transition}
\author[a]{Luc\'ia Castells-Tiestos,}
\author[b,c]{Antonia M. Frassino,}
\author[a]{J\'essica Gon\c{c}alves,}
\author[b,d,e]{and Jorge V. Rocha}
\affiliation[a]{{Departament de F\'\i sica Qu\`antica i Astrof\'\i sica \& Institut de Ci\`encies del Cosmos (ICC), 
Universitat de Barcelona, Mart\'{\i}  i Franqu\`es 1, 08028 Barcelona, Spain}}
\affiliation[b]{Departamento de Matem\'atica, ISCTE -- Instituto Universit\'ario de Lisboa, Avenida das For\c{c}as Armadas, 1649-026 Lisboa, Portugal}
\affiliation[c]{SISSA, International School for Advanced Studies, Via Bonomea 265, 34136 Trieste, Italy}
\affiliation[d]{Centro de Astrof\'isica e Gravita\c{c}\~ao -- CENTRA, Instituto Superior T\'ecnico -- IST, \\
Universidade de Lisboa - UL,
Avenida Rovisco Pais 1, 1049-001 Lisboa, Portugal}
\affiliation[e]{Instituto de Telecomunica\c{c}\~oes--IUL, Avenida das For\c{c}as Armadas, 1649-026 Lisboa, Portugal}
\emailAdd{lucia.castells@icc.ub.edu}
\emailAdd{jessica.goncalves@fqa.ub.edu}
\emailAdd{antonia.micol.frassino@iscte-iul.pt}
\emailAdd{jorge.miguel.rocha@iscte-iul.pt}
\abstract{
The AdS soliton is a horizonless, regular solution of anti-de Sitter gravity in which a compact spatial direction smoothly caps off in the bulk. It is obtained from a black brane geometry through a double Wick rotation. The soliton and the brane spacetimes are interpreted holographically as gravitational duals of a confining ground state and a deconfined thermal plasma on the boundary theory, respectively, and they are separated by a first-order phase transition at a critical temperature determined by the size of the compact spatial direction.
We compute the static tidal Love numbers of the AdS soliton under linearized plane wave metric perturbations that distort the induced geometry of the spacetime's asymptotic boundary. 
These external force terms source bulk normalizable modes, which determine the linear response of the holographic stress tensor. It is first shown that these Love numbers match those of the AdS black brane as a consequence of an exact mapping between the two spacetimes, even though metric perturbations of the two backgrounds generically transform under different symmetry groups.
Then we study how geometric deformations of the boundary of AdS modify the free energy of the AdS soliton and compare it against the corresponding perturbations of the free energy of the compactified AdS black brane. This provides a perturbative probe of the soliton/brane phase transition beyond homogeneous background thermodynamics. A non-trivial comparison requires the consideration of quadratic perturbations. We compute such corrections to the differences of the two free energies, and how they translate into a quadratic shift of the confinement/deconfinement critical temperature.
Our results for the free energy are valid for $3 \leq n \leq 7$, where $n$ is the boundary spacetime dimension. We point out that, in the case of a $(2+1)$-dimensional field theory, the Love numbers of the competing geometries cancel each other precisely at the unperturbed transition temperature.
}

\begin{document}
\maketitle
\flushbottom

%%%%%%%%%%%%%%%%%%%%%%%%%%%%%%%%%%%%
\section{Introduction}

Strongly coupled quantum field theories often possess rich phase diagrams with multiple competing phases and associated phase transitions~\cite{Hartnoll:2018xxg, Ammon:2015wua}. Typically, such systems are also notoriously difficult to tackle analytically, due to the inadequacy of perturbative tools in those contexts.

The gauge-gravity correspondence~\cite{Maldacena:1997re, Gubser:1998bc, Witten:1998qj, Casalderrey-Solana:2011dxg} circumvents this issue thanks to its strong/weak nature, thus allowing perturbative control by exploiting the dual gravitational dynamics. 
One of the sharpest examples of the application of this correspondence is the description of the confinement/deconfinement transition in $\mathcal{N}=4$ super Yang-Mills theory on a spatial 3-sphere $S^3$ in an appropriate regime of the coupling (i.e., at large $N$ and at large 't Hooft coupling, where $SU(N)$ is the theory's gauge group) as the holographic dual~\cite{Witten:1998zw} of the Hawking-Page transition~\cite{Hawking:1982dh} between thermal global anti-de Sitter (AdS) space and the Schwarzschild-AdS black hole. However, such a phase transition cannot occur at any finite temperature if the gauge theory lives on infinite flat space $\mathbb{R}^3$, whereby conformal invariance leaves the temperature as the only scale; in this case the theory is always in the deconfined phase~\cite{Witten:1998zw}. Nevertheless, by compactifying one of the spatial directions on a circle $S^1$ we reintroduce a second scale and, with it, a phase transition at infinite volume~\cite{Witten:1998zw, Surya:2001vj}. In this setting, there are again two classical gravity spacetimes sharing the same asymptotically AdS structure with one direction compactified: at fixed temperature, the AdS soliton~\cite{Horowitz:1998ha} and the planar AdS black brane compete in the canonical ensemble.
Following the Euclidean path integral interpretation of gravitational thermodynamics~\cite{Gibbons:1976ue}, whichever has lower free energy density dominates the ensemble. The dual gauge theory is in a confined or deconfined state depending on whether the soliton or the black brane is favored, giving rise to a first-order phase transition when their free energy densities are equal.

This picture, however, rests on maximal homogeneity: both competing geometries are translationally invariant along every noncompact boundary direction, so the transition is controlled by only two numbers, the periods of the Euclidean time circle and of the compact spatial circle.
The soliton dominates at low temperature and the black brane at high temperature, reproducing the confinement/deconfinement transition of the boundary theory.
A natural question is how much of this competition survives once maximal homogeneity is abandoned. 
If the boundary theory is deformed by a weak, static, but no longer homogeneous source, does the difference in the free energies of the two saddles receive perturbative corrections? 

Gravitational tidal response provides a natural tool to address this question: a boundary metric perturbation induces a linear response in the dual stress tensor, and the proportionality coefficient relating the two defines a gravitational Love number.\footnote{See \cite{Chakraborty:2026qru, Rodriguez:2026iot}  for recent reviews on tidal Love numbers.} This analysis was performed for AdS black branes in Ref.~\cite{Emparan:2017qxd} by considering plane wave perturbations ---compactifying one spatial dimension does not alter the result---, and the effect was coined \textit{geometric polarization}.\footnote{The extension to non-rotating black holes in global AdS was performed in~\cite{Franzin:2024cah}.}
Here, we first present the corresponding results for the AdS soliton, finding perfect matching between the Love numbers of both spacetimes, for any dimension. 
This agreement follows from the double analytic continuation relating the two geometries: in Euclidean signature they are the same smooth manifold, with the roles of the thermal circle and of the compact spatial circle exchanged. The map is nevertheless not trivial at the level of the perturbations, since it exchanges perturbation channels: for example, a component that transforms as a vector of the black brane may transform as a tensor of the soliton, and vice versa.

This linear response feeds back into the free energy. For plane wave perturbations, the first-order corrections to the free energy vanish identically once averaged over the non-compact directions. Therefore, to assess how such a symmetry breaking deformation affects the holographic phase transition, it is necessary to compute perturbative corrections up to second order.

The dependence of the free energy on the background geometry has been studied in several related settings. Weak spatial deformations of flat space at fixed volume were shown to lower the free energy of free scalar and Dirac theories in $2+1$ dimensions~\cite{Fischetti:2018vacua}, and this analysis was subsequently extended to holographic conformal field theories at finite temperature~\cite{Cheamsawat:2018geometry}. 
Other holographic studies have investigated the response of strongly coupled theories to deformations of the boundary geometry, focusing on their thermodynamic properties, stress tensor response and transport coefficients~\cite{Donos:2014helical, Andrade:2018metric}.
More broadly, connections between gravitational tidal response and black hole thermodynamics have been recently explored, showing how external perturbations modify the free energy through the induced polarization of black holes~\cite{Cohen:2026pbv}.

Here we use the geometric (tidal) response to compare two competing phases with the same deformed boundary geometry. The free energies of the perturbed AdS soliton and of the perturbed compactified AdS black brane are determined not only by their background stress tensors and the prescribed boundary metric deformations, but also by the associated Love numbers. It turns out that the $(2+1)$-dimensional boundary is special: in that case ---and in that case only--- the Love number contributions cancel out when computing the difference in the free energies of the two perturbed spacetimes, evaluated at the critical temperature for which the unperturbed free energies match. The formulas we obtain yield a phase-selection rule and an explicit shift of the confinement/deconfinement temperature resulting from plane wave perturbations of the boundary.
As a by-product, we show that our black brane result reproduces exactly the fixed-volume free energy of Ref.~\cite{Cheamsawat:2018geometry}, which identifies the quantity computed there with the scalar Love number of Ref.~\cite{Emparan:2017qxd} , and we extend that analysis to vector deformations, which instead increase the free energy at fixed volume.

It is instructive to compare this setup with equilibrium statistical mechanics and linear response theory~\cite{PathriaBeale2011, Chandler1987, Chaikin_Lubensky_1995, Landau_Lifshitz_1980}.
In that context, one typically considers a Hamiltonian system perturbed by weak static sources $\epsilon J_a$ coupled to operators $\mathcal{O}_a$, where the collective label $a$ may include spatial coordinates or tensor indices. The static susceptibility $\chi_{ab}$ is then defined as the linear coefficient governing how the expectation value of $\mathcal{O}_a$ responds to weak deformations $J_b$,
\begin{equation}
  \delta\vev{\mathcal{O}_a}
  =
  \epsilon\,
  \chi_{ab} J_b
  +
  \order{\epsilon^2}.
\label{eq:static_response}
\end{equation}
The free energy $F$ is computed directly from the partition function, and receives perturbative corrections induced by $J_a$,
\begin{equation}
  \delta F
  =
  - \epsilon J_a\vev{\mathcal{O}_a}_0
  - \frac{\epsilon^2}{2} J_a\chi_{ab}J_b
  + \order{\epsilon^3}.
\label{eq:free_energy_StatMech}
\end{equation}
In cases in which the linear term averages to zero (this will happen in our setting) the dominant correction to the free energy is quadratic in the sources $J_a$ and is controlled by the static susceptibility $\chi_{ab}$.

In AdS gravity, such susceptibilities are precisely the tidal Love numbers determining the geometric polarization~\cite{Emparan:2017qxd}, while the sources $J_a$ are identified with boundary metric perturbations and the operators $\mathcal{O}_a$ correspond to the renormalized holographic stress tensor.
We will show that the second-order free energy receives two further
contributions with no analog in Eq.~\eqref{eq:free_energy_StatMech}, i.e., not all quadratic terms are proportional to the Love numbers. The additional contributions are contact terms proportional to the background stress tensor itself and terms fixed by quadratic boundary metric perturbations. 
Neither term is separately gauge invariant, but their sum with the Love number contributions is, as dictated by the Ward identities of the boundary theory. It is only this combination of the Love numbers, background stress tensor, and additional geometric boundary data that yields a physical result for the free energy.

The rest of the paper is organized as follows. Section~\ref{sec:setup} reviews the two gravitational background geometries we study, and compares their unperturbed free energies in the canonical ensemble. In Section~\ref{sec:response} we analyze linear perturbations of the AdS soliton background, deriving the corresponding master equations, and we show that its Love numbers are the same as the Love numbers of the (compactified) AdS black brane at the critical temperature.
Section~\ref{sec:HoloST} is devoted to computing the expectation value of the renormalized boundary stress tensor, as dictated by holography. 
In Section~\ref{sec:free} we consider quadratic perturbations to the boundary metric and determine the corresponding corrections to the free energy. 
The general formalism is developed for boundary dimension $3\leq n\leq7$.
In Section~\ref{sec:nequals3} we then consider two applications of these results in $n=3$. 
In subsection~\ref{sec:temperature-shift} we compute the perturbative shift of the critical temperature in the associated confinement/deconfinement phase transition.
In subsection~\ref{sec:SpatialDeformations} we analyze the dependence of the free energy on small deformations of the boundary geometry away from flatness, at fixed volume and finite temperature.
We conclude in Section~\ref{sec:conclusions}, where we also discuss connections to related work in different settings and possible extensions.
Details about the second-order correction to the free energy, gauge invariance and Ward identities are relegated to various Appendices. We also collect explicit expressions for the holographic renormalized stress tensor in terms of the Love numbers in the Appendices.

\bigskip
\noindent
\textbf{Notation and conventions:}
We reserve underlined lowercase letters from the beginning of the Latin alphabet ($\ula, \ulb, \dots$) to indicate bulk spacetime coordinates ($n+1$ in total), and underlined lowercase letters from the beginning of the Greek alphabet ($\ulalpha, \ulbeta, \dots$) to denote all field theory directions ($n$ in total). 
In addition, we use underlined lowercase letters from the middle of the Latin alphabet ($\ull, \ulm, \dots$) to indicate field theory directions apart from the timelike coordinate $t$, the compact coordinate $y$ and the plane wave vector direction $z$, which will be singled out. 
Underlined capital letters from the beginning of the Latin alphabet ($\ulA, \ulB, \dots$) will denote field theory directions apart from the compact coordinate $y$ and the plane wave vector direction $z$ (as will be appropriate for the soliton geometry).
Underlined capital letters from the middle of the Latin alphabet ($\ulI, \ulJ, \dots$) will denote field theory directions apart from the time coordinate $t$ and the plane wave vector direction $z$ (as will be appropriate for the black brane geometry).
To keep the holographic stress tensor expressions compact, we set $\mu_s=v_0^{-n}$ and $\mu_b=v_h^{-n}$, where $v$ is the holographic coordinate used to describe the bulk metrics, $v_0$ is the value of that coordinate at which the soliton caps off smoothly, and $v_h$ refers to the location of the event horizon of the black brane. 
We shall denote the free energy by $F$, and its density by $\F$, which is obtained from the former upon divition by the volume $V$. They are directly related ---but distinct--- quantities, and also proportional to the renormalized Euclidean action $I_{\mathrm{E,ren}}=\beta F$, where $\beta$ is the inverse of the temperature $T$.
An index `$s$' or `$b$' appearing on any given quantity will be used to distinguish between the `soliton' and the `black brane', respectively.
$G$ denotes the bulk Newton constant, and we reserve $R$ to represent the AdS length scale and $L$ for the length of the periodic coordinate $y$. We adopt natural units throughout the paper, setting $c=\hbar=1$. Therefore, the length dimensions of the main quantities we will use, considering an $(n+1)-$dimensional bulk, are: $[G]=(\text{length})^{n-1}$, $[R] = [L] =[\beta]=\text{length}$, $[T]=[F]=(\text{length})^{-1}$, $[\F]=(\text{length})^{1-n}$, $[\mu]=(\text{length})^{-n}$, $[V]=(\text{length})^{n-2}$.

%%%%%%%%%%%%%%%%%%%%%%%%%%%%%%%%%%%%%%%%%%%%%%%%
\section{Background geometries and phase transition}\label{sec:setup}

We consider the $(n+1)$-dimensional (planar) AdS soliton geometry
\begin{equation}
  ds^2
  = g_{\ula\,\ulb}^{s (0)} \, dx^{\ula} dx^{\ulb} 
  = \frac{R^2}{v^2} \left[
    \frac{dv^2}{f_s(v)}
    - dt^2
    + \sum_{\ull=1}^{n-3} dx_{\ull}^2
    + dz^2
    + f_s(v) dy^2
    \right]\,,
    \label{eq:ads_soliton}
\end{equation}
where $R$ is the AdS length scale and
\begin{equation}
  f_s(v)=1-\left(\frac{v}{v_0}\right)^n \,.
\end{equation}
This is a solution of the Einstein equations with a cosmological constant $\Lambda=-n(n-1)/(2R^2)$ and is related to the original AdS soliton metric presented in~\cite{Horowitz:1998ha} by a change of coordinates, $r= R^2/v$. We refer to $v$ as the holographic coordinate.
We single out the coordinate $z$ from the other noncompact spatial coordinates $x_{\ull}$ for later convenience: the momentum of the plane wave perturbations considered will be aligned with this direction.
The coordinate $y$ is taken to be compact, in such a way that the spacetime caps off smoothly in the bulk at $v=v_0$.
Regularity there fixes the periodicity of $y$ to be
\begin{equation}
  L := \Delta y = \frac{4\pi v_0}{n}\,.
  \label{eq:y_period}
\end{equation}
For later reference, it is convenient to define
\begin{equation}
  \mu_{s} := v_{0}^{-n} = \left(\frac{4\pi}{n L}\right)^{n}\,.
\end{equation}

The line element~\eqref{eq:ads_soliton} is asymptotically AdS, possessing a timelike boundary at $v=0$ characterized by having a flat renormalized induced metric: 
\begin{equation}
  \lim_{v\to0} \frac{v^2}{R^2} g_{\ulalpha\,\ulbeta}^{s(0)}
  =
  \eta_{\ulalpha\,\ulbeta}
  \,.
\label{eq:flat_boundary}
\end{equation}
The competing thermal phase is the planar AdS$_{n+1}$ black brane,
\begin{equation}
  ds^2
  = g_{\ula\,\ulb}^{b(0)} \, dx^{\ula} dx^{\ulb} 
  =
  \frac{R^2}{v^2} \left[
    \frac{dv^2}{f_b(v)}
    - f_b(v) dt^2
    + \sum_{\ull=1}^{n-3} dx_{\ull}^2
    + dz^2
    + dy^2
    \right]\,,
  \label{eq:black_brane}
\end{equation}
where 
\begin{equation}
  f_b(v)=1-\left(\frac{v}{v_h}\right)^n\,,
\end{equation}
and we consider again the $y$-coordinate compactified as before, in order to match the asymptotics of the AdS soliton.
In this case, regularity at the horizon, $v=v_h$, demands the periodicity of the Euclideanized time coordinate $\tau=i t$ to be
\begin{equation}
  \beta:=\Delta \tau = \frac{4\pi v_h}{n}\,.
\end{equation}
This periodicity is inversely related to the temperature, $\beta=T^{-1}$, and 
it will also be convenient to introduce~\cite{Emparan:2017qxd}
\begin{equation}
  \mu_{b} := v_{h}^{-n} = \left(\frac{4\pi T}{n}\right)^{n}\,.
\end{equation}

The difference between the free energies of these two spacetimes is given by~\cite{Surya:2001vj}
\begin{equation}
    \label{eq:diff_F_bkg}
\Delta F = F_b - F_s = \frac{L\, V}{16\pi G R^{n+1}} \left(\frac{4\pi R^2}{n}\right)^n \left( L^{-n} - \beta^{-n} \right) = \frac{L R^{n-1} V}{16\pi G} \left( \mu_{s} - \mu_{b} \right)\,,
\end{equation}
where $V$ is the coordinate volume of the noncompact directions $z$ and $x_{\ull}$. Since $V$ is infinite, we will work with the free energy density $\F=F/V$, which still includes the length $L$ of the compact direction.

Eq. \eqref{eq:diff_F_bkg} changes sign when the Euclidean time and $y$-coordinate periodicities are exchanged, so the phase transition between the unperturbed AdS soliton and the unperturbed compactified black brane takes place when 
$\beta = L$\,.
By varying the temperature $T=\beta^{-1}$ while holding fixed the size of the asymptotic circle, set by $v_{0}$, it is clear that the soliton and brane exchange dominance at
\begin{equation}
  T = T_{c} \equiv \frac{n}{4\pi v_{0}} = L^{-1},
\label{eq:Tc}
\end{equation}
the critical temperature for the holographic confinement-deconfinement transition~\cite{Surya:2001vj}. For $T>T_{c}$ the brane (deconfined phase) has lower free energy, while for $T<T_{c}$ the
soliton (confined phase) dominates.

%%%%%%%%%%%%%%%%%%%%%%%%%%%%%%%%%%%%%%%%%%%%
\section{Linear response and Love numbers}\label{sec:response}

To compute the static Love numbers of the asymptotically AdS spacetimes of interest, we consider static plane wave deformations with {\em finite} momentum $k$ along a noncompact spatial direction, which we select to be $z$,\footnote{To obtain the Love numbers it is sufficient to truncate the metric perturbations at linear order, as we do in this section. However, in Section~\ref{sec:free} we shall need to extend the perturbative expansion up to quadratic order.}
\begin{equation}
  g_{\ula\,\ulb} = 
  g^{(0)}_{\ula\,\ulb} + \frac{R^{2}}{v^{2}}\, h_{\ula\,\ulb}(v)\, e^{\,i k z}\,.
\label{eq:pert}
\end{equation}
Here, the superscript $^{(0)}$ denotes either one of the background geometries of the previous section. Assuming fluctuations of the form~\eqref{eq:pert}, the linear perturbation equations become a set of second-order ordinary differential equations, labeled by the wave number $k$.\footnote{We implicitly assume that perturbations $h_{\ula\,\ulb}$ are real, so that the complex exponential should really be understood as its real part, implying that a mode of momentum $k$ is always accompanied by a mode of momentum $-k$.} Linear perturbations of the AdS soliton were studied in~\cite{Constable:1999gb} to determine the normal mode spectrum of its graviton excitations (see also~\cite{Haehl:2012tw}). A linear perturbation analysis on the AdS soliton background was also performed in~\cite{Cardoso:2013vpa}, having in mind high energy collisions of pointlike sources in the bulk.\footnote{See also~\cite{Lu:2025zwx} for an extension to the charged AdS soliton case, but limited to scalar field perturbations.} However, in all these cases a different gauge-fixing scheme was adopted.

Under infinitesimal diffeomorphisms of the form $x^{\ula} \to x^{\ula} + \xi^{\ula}(v) e^{\,i k z}$ the metric perturbations transform as $h_{\ula\,\ulb}\to h_{\ula\,\ulb}-2\nabla_{({\ula}}\xi_{{\ulb})}$ and we can use this freedom to fix radial gauge from the outset, so that
\begin{equation}
  h_{v\ulb} = 0\,.
\label{eq:radial_gauge}
\end{equation}
Simultaneously, the gauge freedom in combination with the linearized Einstein equations allow us to also fix
\begin{equation}
  h_{tz} = 0\,, \qquad 
  h_{zy} = 0\,, \qquad h_{z \,\ull} = 0\,,
\label{eq:more_gauge_fix}
\end{equation}
with $\ull=1,\dots,n-3$. This still leaves a residual gauge freedom that modifies $h_{tt}$, $h_{yy}$, $h_{\ull\,\ull}$ and $h_{zz}$.
In addition, we demand that the non-vanishing perturbations $h_{\ulalpha\,\ulbeta}$ attain finite values at the boundary,
\begin{equation}
  \lim_{v\to0}h_{\ulalpha\,\ulbeta}(v) = \olh_{\ulalpha\,\ulbeta}\,.
\end{equation}
At the boundary, part of the residual gauge freedom can be used to fix $\olh_{zz}=0$, while shifting $\olh_{tt}$, $\olh_{yy}$ and $\olh_{\ull\,\ull}$ by a constant in such a way that the trace defined in Eq.~\eqref{eq:Hs-soliton} below remains invariant,
\begin{equation}
  \olh_{tt} \to \olh_{tt} + c\,,
  \qquad
  \olh_{yy} \to \olh_{yy} - c\,,
  \qquad
  \olh_{\ull\,\ull} \to \olh_{\ull\,\ull} - c\,.
\end{equation}

In the perturbed case, one defines the renormalized induced metric $\gamma_{\ulalpha\,\ulbeta}$ at the AdS boundary similarly to what was done for the backgrounds in~\eqref{eq:flat_boundary}, 
\begin{equation}
  \gamma_{\ulalpha\,\ulbeta}
  \equiv
  \lim_{v\to0} \frac{v^2}{R^2} g_{\ulalpha\,\ulbeta}
  =
  \eta_{\ulalpha\,\ulbeta} + \olh_{\ulalpha\,\ulbeta} e^{ikz}
  \,.
\label{eq:renormalized_boundary_metric}
\end{equation}
Equivalently, the renormalized boundary metric features plane wave perturbations of the form
\begin{equation}
  \delta\gamma_{\ulalpha\,\ulbeta}
  =
  \lim_{v\to0} \frac{v^2}{R^2} 
    \delta g_{\ulalpha\,\ulbeta}
  =
  \olh_{\ulalpha\,\ulbeta} e^{\,i k z}\,,
\label{eq:pert_boundary_metric}
\end{equation}
where $\delta g_{\ulalpha\,\ulbeta} = g_{\ulalpha\,\ulbeta}- g^{(0)}_{\ulalpha\,\ulbeta}$ and $\delta \gamma_{\ulalpha\,\ulbeta} = \gamma_{\ulalpha\,\ulbeta}- \eta_{\ulalpha\,\ulbeta}$.
Non-vanishing $\olh_{\ulalpha\,\ulbeta}$ yield non-normalizable bulk perturbations that represent external tidal forces acting on the background.

The standard formalism to tackle perturbations of AdS black branes was worked out by Kovtun and Starinets~\cite{Kovtun:2005ev}. 
In that context, fluctuations are classified as scalars, vectors and tensors according to their transformation properties under $O(n-2)$ rotations (and reflections) in the hyperplane orthogonal to $z$ (and to $v$ and $t$, as well).\footnote{The background AdS brane metric displays $O(n-2)$ symmetry on surfaces of constant $z$, $v$ and $t$.} One then works with gauge-invariant master variables $Z_j$ built only from spin-$j$ fields under this $O(n-2)$ group.
Since we consider the $y$ direction to be compactified, this coordinate is singled out with respect to the remaining spatial boundary coordinates, $x_{\ull}$, and the symmetry group is broken down to $O(n-3)$.
Therefore, differently from~\cite{Kovtun:2005ev}, one might classify metric perturbations of the AdS brane according to the little group $O(n-3)$ of rotations (and reflections) in the hyperplane orthogonal to both $z$ and $y$.\footnote{A tensor of $O(n-2)$ decomposes into a tensor, a vector and a scalar under the little group $O(n-3)$. Similarly a vector of $O(n-2)$ decomposes into a vector and a scalar. Therefore we would have scalars of the little group obeying all three types of master equations, as well as vectors of the little group satisfying both vector and tensor master equations of the larger group.
} 
This little group is shared by the AdS soliton background: in this case it results from breaking the Lorentzian symmetry group $O(n-3,1)$ by fixing a timelike vector. However, it is more convenient to decompose perturbations of the AdS soliton into tensors, vectors and scalars of the Lorentzian group $O(n-3,1)$, as this will allow us to relate the master variables for the two spacetimes more easily. 
For clarity, we will continue to refer to perturbation sectors according to their representation under the larger $O(n-3,1)$ symmetry group (for the AdS soliton case) and the $O(n-2)$ symmetry group (for the AdS brane case). This classification is summarized in Fig. \ref{fig:pert-decomposition}.
\begin{figure}[!t]
  \centering
  \providecommand{\ull}{\underline{l}}
\providecommand{\ulm}{\underline{m}}
\colorlet{pertScal}{blue!70!black}
\colorlet{pertVec}{red!75!black}
\colorlet{pertTens}{green!45!black}
\tikzset{
  pertmat/.style={matrix of math nodes,
    left delimiter={[}, right delimiter={]},
    column sep={2.55em,between origins}, row sep={2.05em,between origins},
    nodes={anchor=center, inner sep=1.5pt}},
  pertlab/.style={text height=1.5ex, text depth=.3ex, inner sep=1pt},
  pertS/.style={draw=pertScal, thick, ellipse, inner sep=-1.5pt},
  pertV/.style={draw=pertVec,  thick, rounded corners=2pt, inner sep=2pt},
  pertT/.style={draw=pertTens, thick, rounded corners=3pt, inner sep=3.5pt},
  pertkey/.style={font=\small, anchor=west, inner sep=1pt},
}
\providecommand{\pertTrace}[2]{%
  \path let \p1=($(#2)-(#1)$), \n1={atan2(\y1,\x1)}, \n2={veclen(\x1,\y1)} in
    node[draw=pertScal, thick, dashed, rounded rectangle, rotate=\n1,
         minimum width=\n2+2.3em, minimum height=1.55em]
    at ($(#1)!0.5!(#2)$) {};}
\providecommand{\pertCoordLabels}[1]{%
  \foreach \lab [count=\i] in {z,t,x_{\ull},y,v}{
    \node[pertlab, anchor=east]  at ([xshift=-1.1em]#1-\i-1 -| #1.west) {$\lab$};
    \node[pertlab, anchor=south] at ([yshift=0.35em]#1.north -| #1-1-\i) {$\lab$};}}
\begin{tikzpicture}
  \matrix (a) [pertmat] {
    h_{zz} & 0 & 0 & 0 & 0 \\
    0 & h_{tt} & h_{t\ull} & h_{ty} & 0 \\
    0 & h_{t\ull} & h_{\ull\ulm} & h_{\ull y} & 0 \\
    0 & h_{ty} & h_{\ull y} & h_{yy} & 0 \\
    0 & 0 & 0 & 0 & 0 \\
  };
  \pertCoordLabels{a}
  \node[align=center, anchor=south] at ([yshift=2.0em]a.north)
       {(a) AdS soliton\\[1pt] {\small $O(n-3,1)$ acting on $(t,x_{\ull})$}};
  \node[pertS, fit=(a-1-1)] {};
  \node[pertS, fit=(a-4-4)] {};
  \node[pertT, fit=(a-2-2)(a-3-3)] {};
  \pertTrace{a-2-2}{a-3-3}
  \node[pertV, fit=(a-2-4)(a-3-4)] {};
  \node[pertV, fit=(a-4-2)(a-4-3)] {};

  \matrix (b) [pertmat, anchor=west] at ([xshift=5.2em]a.east) {
    h_{zz} & 0 & 0 & 0 & 0 \\
    0 & h_{tt} & h_{t\ull} & h_{ty} & 0 \\
    0 & h_{t\ull} & h_{\ull\ulm} & h_{\ull y} & 0 \\
    0 & h_{ty} & h_{\ull y} & h_{yy} & 0 \\
    0 & 0 & 0 & 0 & 0 \\
  };
  \pertCoordLabels{b}
  \node[align=center, anchor=south] at ([yshift=2.0em]b.north)
       {(b) AdS black brane\\[1pt] {\small $O(n-2)$ acting on $(x_{\ull},y)$}};
  \node[pertS, fit=(b-1-1)] {};
  \node[pertS, fit=(b-2-2)] {};
  \node[pertV, fit=(b-2-3)(b-2-4)] {};
  \node[pertV, fit=(b-3-2)(b-4-2)] {};
  \node[pertT, fit=(b-3-3)(b-4-4)] {};
  \pertTrace{b-3-3}{b-4-4}

  \coordinate (key) at ($(a.south east)!0.5!(b.south west)+(0,-1.6em)$);
  \node[draw=pertTens, thick, rounded corners=3pt, minimum width=1.6em, minimum height=1em]
       (k1) at ([xshift=-17.5em]key) {};
  \node[pertkey] (t1) at ([xshift=0.3em]k1.east) {tensors: $\tfrac12 n(n-3)$};
  \node[draw=pertVec, thick, rounded corners=2pt, minimum width=1.6em, minimum height=1em]
       (k2) at ([xshift=1.3em]t1.east) {};
  \node[pertkey] (t2) at ([xshift=0.3em]k2.east) {vectors: $n-2$};
  \node[draw=pertScal, thick, ellipse, minimum width=1.6em, minimum height=1em]
       (k3) at ([xshift=1.3em]t2.east) {};
  \node[pertkey] (t3) at ([xshift=0.3em]k3.east) {scalars: $3$};
  \node[draw=pertScal, thick, dashed, rounded rectangle, minimum width=1.6em, minimum height=1em]
       (k4) at ([xshift=1.3em]t3.east) {};
  \node[pertkey] (t4) at ([xshift=0.3em]k4.east) {trace (a scalar)};
\end{tikzpicture}
  \caption{Classification of the boundary metric perturbations
    $\olh_{\ulalpha\,\ulbeta}$ for general $n$, in the gauge
    \eqref{eq:radial_gauge}--\eqref{eq:more_gauge_fix}. Rows and columns are ordered
    as $(z,t,x_{\ull},y,v)$; the $x_{\ull}$ row and column stand for the $n-3$
    directions $\ull,\ulm=1,\dots,n-3$. (a)~AdS soliton, decomposed under
    $O(n-3,1)$ acting on $(t,x_{\ull})$. (b)~AdS black brane, decomposed under
    $O(n-2)$ acting on $(x_{\ull},y)$. The double Wick rotation
    \eqref{eq:mapping_perts} exchanges the $t$ and $y$ rows and columns. Components
    such as $h_{t\ull}$ and $h_{\ull y}$ belong to different channels in the two
    backgrounds and produce the Love number differences in
    \eqref{eq:deltaF-higher-n}. For $n=3$ the $x_{\ull}$ row and column, and the
    tensor sector, are absent.}
  \label{fig:pert-decomposition}
\end{figure}

The gauge-fixing implemented by Eqs.~\eqref{eq:radial_gauge} and~\eqref{eq:more_gauge_fix} leaves a total of $n(n-3)/2$ independent tensor components, $n-2$ independent vector components, and exactly $3$ scalar components, namely $h_{zz}$, $h_{yy}$ and the trace $h$ defined below.\footnote{It turns out that there are no components $h_{\ulalpha\,\ulbeta}$ that transform as a vector in the black brane background but as a scalar in the soliton geometry, or vice versa. This contrasts with the existence of certain perturbation components that transform as a tensor in one background and as a vector or a scalar in the other.} 
From these non-vanishing $h_{\ulalpha\,\ulbeta}$ and their derivatives, one builds gauge invariant combinations, which we shall denote by $Z_j(v)$. 
Each of these naturally falls within one of the channels (scalar, vector or tensor) and yields a master variable that satisfies a decoupled differential (master) equation~\cite{Kovtun:2005ev}, as mentioned before. 
In addition to these master equations, one obtains first-order constraint equations for the metric components.
Once solutions for all master variables are obtained, constraint equations are solved and boundary conditions $\olh_{\ulalpha\,\ulbeta}$ are prescribed, one can fully reconstruct all metric perturbations.

It is convenient to define the master variables $Z_j$ for perturbations of the AdS soliton as:
\begin{flalign}
  h_{\ulA\,\ulB}^T(v) &= 
   \olh^T_{\ulA\,\ulB} Z_2(v)\,, \label{eq:Z-tensor} \\
  h_{y\,\ulA}(v) &= 
   \olh_{y\,\ulA} Z_1(v)\,, \label{eq:Z-vector} \\
  -h_{yy}(v) &+
   \frac{1}{2}\left(\frac{n}{n-2} - f_s\right) h(v) = \olH_s Z_0(v)\,, \label{eq:Z-scalar}
\end{flalign}
where $h=\delta^{\ull\,\ulm} h_{\ull\,\ulm}-h_{tt} = \eta^{\ulA\,\ulB} h_{\ulA\,\ulB}\,,$ with $\,\ulA,\ulB=0,\dots,n-3$, and we defined the $0$-th coordinate to represent $t$. Moreover, 
\begin{equation}
\olh^T_{\ulA\,\ulB}= \olh_{\ulA\,\ulB}-\frac{1}{n-2}\eta_{\ulA\,\ulB} \olh
\label{eq:hABT-soliton}
\end{equation}
is a constant symmetric traceless tensor of $O(n-3,1)$, while $\olh_{y\,\ulA}$ is a constant vector, and
\begin{equation}
\olH_s=-\olh_{yy}+\frac{\olh}{n-2}  
\label{eq:Hs-soliton}
\end{equation}
is the boundary value of the combination~\eqref{eq:Z-scalar}.
These quantities are gauge-invariant combinations that match the master variables for perturbations of the black brane~\cite{Kovtun:2005ev, Emparan:2017qxd} under a mapping that we will spell out shortly.

Applying the Kovtun-Starinets procedure to the case of perturbations of the AdS$_{n+1}$ soliton yields the following master equations:
\begin{flalign}
    &Z_2'' - \frac{\,n-f_s\,}{v f_s}\, Z_2' - \frac{k^{2}}{f_s}\, Z_2 = 0\,,\qquad
  \label{eq:master-tensor}\\
    &Z_1'' - \frac{n-1}{v}\, Z_1' - \frac{k^{2}}{f_s}\, Z_1 = 0\,,
  \label{eq:master-vector}\\
    &Z_0'' + \frac{1}{v} \left[ 1- n \frac{(2f_s -1)(n-2)f_s+n}{(n-2)f_s^2+nf_s}\right] Z_0' +\frac{1}{f_s} \left[ \frac{(1-f_s)^2 (n-2)n^2}{((n-2)f_s+n)v^2} -k^2 \right]Z_0 = 0\,.
  \label{eq:master-scalar}
\end{flalign}
These equations are \emph{identical} to the master equations governing perturbations of the AdS$_{n+1}$ black brane, once we replace the function $f_s(v)$ with $f_b(v)$, or equivalently interchange $v_0 \leftrightarrow v_h$ (which implies $L\leftrightarrow\beta$).\footnote{Eq.~\eqref{eq:master-tensor} exactly agrees with the equation derived in~\cite{Constable:1999gb} for simple transverse-traceless graviton polarizations, once the appropriate conversions between radial coordinates and identification of momentum are made. It also matches the transverse-traceless tensor perturbation equation obtained in~\cite{Haehl:2012tw} for $n=5$.}
Besides the master equations above, the metric components must also satisfy the following first-order constraints:
\begin{eqnarray}
    h' &=& - \frac{n(1-f_s)}{2 f_s^2 v}\, h_{yy} - \frac{1}{f_s}\, h'_{yy}\,,\qquad
  \label{eq:constraint1}\\
    h'_{zz} &=& - \frac{n(1-f_s)((3n-2)f_s-n)+4f_s k^2 v^2}{2f_s^2 v((n-2)f_s+n)}\, h_{yy} \nonumber\\
    && - \frac{n(f_s-1)}{((n-2)f_s+n)f_s} \,h'_{yy} - \frac{2k^2 v}{(n-2)f_s+n} \,h\,.
  \label{eq:constraint2}
\end{eqnarray}

Expanding Eqs.~(\ref{eq:master-tensor}--\ref{eq:master-scalar}) around $v=0$, one finds that near the boundary all master variables have the common form
\begin{equation}
  Z_j(v) = {\cal A}_j\,\bigl[1 + \cdots\bigr] + {\cal B}_j\, v^{n}\,\bigl[1 + \cdots\bigr]\,, \qquad j=0,1,2\,.
  \label{eq:Zexp}
\end{equation}
The coefficient ${\cal A}_j$ is the
non-normalizable mode fixed by the boundary source $\olh_{\ulalpha\,\ulbeta}$, ${\cal B}_j$ is the normalizable response that affects the derived holographic stress tensor, and the Love number of the channel is defined as the dimensionless ratio
\begin{equation}
  \lambda_j \;\equiv\; R^{\,n}\,\frac{{\cal B}_j}{{\cal A}_j}\,, \qquad j=0,1,2\,.
  \label{eq:lovedef}
\end{equation}
Given the linearity and homogeneity of the differential equations governing the $Z_j$, one can fix ${\cal A}_j=1$ without loss of generality.
In every channel the near boundary expansion then takes the form
\begin{equation}
  Z_j(v) = 1 - \frac{k^{2}}{2(n-2)}\, v^{2} + \cdots
        + \frac{\lambda_j}{R^{\,n}}\, v^{n} + \cdots , \qquad j=0,1,2\,,
  \label{eq:Zexp2}
\end{equation}
with the understood $v^n\ln(v/\ell)$ term for even $n$.\footnote{Its coefficient is fixed locally by the source and the conformal anomaly; the finite response coefficient depends on the subtraction prescription and reference scale $\ell$.}

To complete the specification of the problem, one imposes regularity in the interior: for the soliton this means demanding smoothness at the cap $v=v_{0}$, which will correspond to analyticity at the horizon $v=v_{h}$ under the mapping to the black brane.
Once this is done, the Love numbers of the AdS soliton can be fully computed, yielding our first main result,
\begin{equation}
  \lambda^{\,s}_{j}(k;v_0) = \lambda^{\,b}_{j}(k;v_h=v_0)\,, 
  \qquad j=0,1,2\,,
\label{eq:equal_TLNs}
\end{equation}
asserting the equality between the tidal Love numbers of the two geometries, for every channel $j$ and every dimension $n$, at the critical temperature~\eqref{eq:Tc}.

This equality is the imprint of a symmetry rather than a numerical accident. The AdS soliton is obtained from the black brane by a double analytic continuation ($t\leftrightarrow iy$, $v_0\leftrightarrow v_h$) that exchanges the capped spatial circle $y$ with Euclidean time~\cite{Horowitz:1998ha}. 
This transformation acts on the background as $g^{(0)}_{tt}\leftrightarrow -g^{(0)}_{yy}$, leaving all other components unchanged.
At the level of the perturbations, the double analytic continuation induces the following mapping: 
\begin{equation}
    h_{tt}\leftrightarrow -h_{yy}\,,
    \qquad\quad
    h_{ty}\leftrightarrow -h_{ty}\,,
    \qquad\quad
    h_{t\,\ull}\leftrightarrow -i\, h_{y\,\ull}\,, \quad 
    (\ull=1,\dots,n-3)
\label{eq:mapping_perts}
\end{equation}
while the remaining independent perturbation components are left untouched.
This transformation maps all master variables of the AdS soliton into the corresponding master variables of the black brane, up to a multiplicative constant:
\begin{equation}
Z_0^s \to Z_0^b\,,
\quad
Z_1^s \to Z_1^b\,, 
\quad
Z_2^s \to Z_2^b \quad 
\left(\text{or } \; 
Z_2^s \to -i\,  Z_2^b\right)\,,
\label{eq:mapping}
\end{equation}
where the ``or'' in the relation for the tensor sectors depends on which polarization one chooses to define that channel. In any case, all tensor perturbations end up obeying the same master equation. This applies equally to the vector channel. The scalar sector, however, is not so straightforward. Scalar perturbations are reconstructed from the scalar master variable and from the first-order constraints, which are also mapped to those of the black brane (refer to Eqs. (2.19) and (2.20) in~\cite{Emparan:2017qxd}). 

In conclusion, we found that the static tidal response of the confining ground state is indistinguishable from that of the deconfined plasma, precisely at the phase transition. 
However, this does not imply equality of the complete stress tensor responses to a fixed boundary source, since background dependent contributions distinguish the two phases and, for $n \geq  4$, the same boundary source excites different channels in the two backgrounds (see Fig.~\ref{fig:pert-decomposition}). This will be illustrated explicitly in the next section.

Boundary metric deformations have also been studied in the large-$D$ limit~\cite{Emparan:2013moa, Emparan:2020inr}, where effective gravitational equations allow the construction of spatially modulated backgrounds and the analysis of their linear response~\cite{Andrade:2018metric}. This framework was identified as a possible route to computing AdS black brane Love numbers, once the required gravitational counterterms are included, and it provides a complementary approach to geometric polarization. Our calculation instead works at fixed spacetime dimension and uses the soliton-brane map to relate the corresponding static response coefficients at matched infrared scales, $v_0=v_h$.

%%%%%%%%%%%%%%%%%%%%%%%%%%%%%%%%%%%
\section{Holographic stress tensor}\label{sec:HoloST}

The linear response coefficients $\lambda_j$ in Eq.~\eqref{eq:lovedef} determine the normalizable modes of the metric perturbation according to Eq.~\eqref{eq:Zexp2}, and these, in turn, fix the dual stress tensor \cite{Balasubramanian:1999re, deHaro:2000vlm}. 
Once the metric fluctuations have been reconstructed from the gauge invariants and the first-order constraints, the expectation value of the renormalized Brown-York tensor can be fully evaluated. For a linear boundary metric deformation, the holographic stress tensor naturally splits into two pieces,
\begin{equation}
  \langle T_{\ulalpha\,\ulbeta} \rangle 
  = 
  \langle T^{(0)}_{\ulalpha\,\ulbeta} \rangle 
  +
  \delta \langle T_{\ulalpha\,\ulbeta} \rangle
  \,,
  \label{eq:Tsplit}
\end{equation}
where $\langle T^{(0)} \rangle$ represents the homogeneous background tensor and $\delta\langle T\rangle$ is the polarization induced by the non-homogeneous source, built from the Love numbers  $\lambda_j$ as prescribed in~\cite{Emparan:2017qxd}. Such a response is linear in the metric perturbations and carries the Love numbers of the active channels. 

For the black brane, this geometric polarization was worked out explicitly for the cases $n=3$ and $n=4$ in~\cite{Emparan:2017qxd}. Using the same procedure, here we provide a formula that applies to boundary dimensions $3\leq n \leq 7$, and general arguments can be made in favor of its validity for arbitrary $n\geq3$.
To do so it is convenient to define
\begin{equation}
    \olh_b=\sum_{\ulI}\olh_{\ulI\,\ulI}\,,
    \qquad
    \olH_b=\olh_{tt}+\frac{\olh_b}{n-2}\,,
    \qquad
    \olh_{\ulI\,\ulJ}^{T}
    =\olh_{\ulI\,\ulJ}-\frac{\delta_{\ulI\,\ulJ}}{n-2}\olh_b\,,
\end{equation}
with indices $\ulI,\ulJ\in\{y,x_{\ull}\}$. The black brane stress tensor then reads
\begin{align}
    \frac{8\pi G}{R^{n-1}}\,
    \langle T_{\ulalpha\,\ulbeta}\rangle_b\,
    dx^{\ulalpha}dx^{\ulbeta}
    &=
    \frac{\mu_b}{2}
    \left[(n-1)dt^2+dz^2+\sum_{\ulI}dx_{\ulI}^2\right]
    \nonumber\\
    &\quad
    +e^{ikz}
    \left(\frac{n\lambda_2^b}{2R^n}+\frac{\mu_b}{2}\right)
    \sum_{\ulI,\ulJ}\olh_{\ulI\,\ulJ}^{T}\,dx_{\ulI} dx_{\ulJ}
    \nonumber\\
    &\quad
    +2e^{ikz}
    \left(\frac{n\lambda_1^b}{2R^n}+\frac{\mu_b}{2}\right)
    \sum_{\ulI}\olh_{t\ulI}\,dt\,dx_{\ulI}
    \nonumber\\
    &\quad
    +\frac{(n-2)\mu_b}{4}\,\olh_{tt}e^{ikz}
    \left[(n-1)dt^2+dz^2+\sum_{\ulI} dx_{\ulI}^2\right]
    \nonumber\\
    &\quad
    +\frac{n(n-2)}{2(n-1)}\,
    \olH_b\,dt^2 e^{ikz}
    \left(\frac{\lambda_0^b}{R^n}
    -\frac{n-2}{2}\mu_b\right)
    \;+\;\frac{\mu_b}{2}\,\olh_{tt}\,dz^2 e^{ikz}
    \nonumber\\
    &\quad
    +\olH_b e^{ikz}
    \left(
    \frac{n\lambda_0^b}{2(n-1)R^n}
    -\frac{(n-2)^2-2}{4(n-1)}\mu_b
    \right)
    \sum_{\ulI} dx_{\ulI}^2
    \nonumber\\
    &\quad
    +\frac{8\pi G}{R^{n-1}}\,
    \delta\langle T_{\ulalpha\,\ulbeta}\rangle_{\mathrm{log},b}\,
    dx^{\ulalpha}dx^{\ulbeta}\,.
    \label{eq:general-n-black-brane-stress-tensor}
\end{align}
In this formula, the first line corresponds to the unperturbed expectation value of the stress tensor, $\langle T^{(0)} \rangle$, the second and third lines contain the contributions from tensor and vector perturbations, respectively, and the fourth, fifth and sixth lines correspond to the scalar contributions. 
We remark that, for $n=3$, the tensor sector is absent and so the second line, containing $\lambda_2^b$, should be omitted in that case.

The contribution $\delta\langle T_{\ulalpha\,\ulbeta}\rangle_{\mathrm{log},b}$ comes from the logarithmic terms in the near-boundary expansions of the metric perturbations and the corresponding holographic counterterms. This logarithmic contribution is therefore present only for even $n$ and depends on the holographic renormalization scheme. Adopting the same scheme as in \cite{Emparan:2017qxd}, it takes the form
\begin{align}
    \frac{8\pi G}{R^{n-1}}\,
    \delta\langle T_{\ulalpha\,\ulbeta}\rangle_{\mathrm{log},b}\,
    dx^{\ulalpha}dx^{\ulbeta}
    &=c_n k^n e^{ikz}
    \left[
    \sum_{\ulI,\ulJ}\olh_{\ulI\,\ulJ}^{T}\,dx_{\ulI} dx_{\ulJ}
    +2\sum_{\ulI}\olh_{t\ulI}\,dt\,dx_{\ulI}
    \right.\nonumber\\
    &\phantom{-\frac{3k^4}{32}\,e^{ikz}\,2\mu}\left.
    +\frac{n-2}{n-1}\olH_b\,dt^2
    +\frac{\olH_b}{n-1}\sum_{\ulI} dx_{\ulI}^2
    \right],
\end{align}
with the overall factor $c_4=-3/32$ and $c_6=1/192$ for the even dimensions that we computed.

An analogous expression can be obtained for the soliton stress tensor. Using the definitions~\eqref{eq:hABT-soliton}--\eqref{eq:Hs-soliton} and $\mu_s=v_0^{-n}$, the stress tensor reads
\begin{align}
    \frac{8\pi G}{R^{n-1}}\,
    \langle T_{\ulalpha\,\ulbeta}\rangle_s\,
    dx^{\ulalpha}dx^{\ulbeta}
    &=
    \frac{\mu_s}{2}
    \left[-dt^2+dz^2-(n-1)dy^2
    +\sum_{\ull=1}^{n-3} dx_{\ull}^2\right]
    \nonumber\\
    &\quad
    +e^{ikz}
    \left(\frac{n\lambda_2^s}{2R^n}+\frac{\mu_s}{2}\right)
    \sum_{\ulA,\ulB}\olh_{\ulA\,\ulB}^{T}\,dx_{\ulA} dx_{\ulB}
    \nonumber\\
    &\quad
    +2e^{ikz}
    \left(\frac{n\lambda_1^s}{2R^n}+\frac{\mu_s}{2}\right)
    \sum_{\ulA} \olh_{y\ulA}\,dy\,dx_{\ulA}
    \nonumber\\
    &\quad
    +\frac{(n-2)\mu_s}{4}\,\olh_{yy}e^{ikz}
    \left[dt^2-dz^2+(n-1)dy^2
    -\sum_{\ull=1}^{n-3} dx_{\ull}^2\right]
    \nonumber\\
    &\quad
    -\frac{n(n-2)}{2(n-1)}\,
    \olH_s\,dy^2 e^{ikz}
    \left(\frac{\lambda_0^s}{R^n}
    -\frac{n-2}{2}\mu_s\right) \;-\; \frac{\mu_s}{2}\,\olh_{yy}\,dz^2 e^{ikz}
    \nonumber\\
    &\quad
    +\olH_s e^{ikz}
    \left(
    \frac{n\lambda_0^s}{2(n-1)R^n}
    -\frac{(n-2)^2-2}{4(n-1)}\mu_s
    \right)
    \left[-dt^2+\sum_{\ull=1}^{n-3} dx_{\ull}^2\right]
    \nonumber\\
    &\quad
    +\frac{8\pi G}{R^{n-1}}\,
    \delta\langle T_{\ulalpha\,\ulbeta}\rangle_{\mathrm{log},s}\,
    dx^{\ulalpha}dx^{\ulbeta}\,,
    \label{eq:general-n-soliton-stress-tensor}
\end{align}
where $\ulA,\ulB$ run over $\{t,x_{\ull}\}$ and the second line, corresponding to the tensor sector contribution, should be omitted for $n=3$.

As in the black brane case, the logarithmic contribution is present only for even $n$ and depends on the holographic renormalization prescription. In our scheme, it reads
\begin{align}
    \frac{8\pi G}{R^{n-1}}\,
    \delta\langle T_{\ulalpha\,\ulbeta}\rangle_{\mathrm{log},s}\,
    dx^{\ulalpha}dx^{\ulbeta}
    &=c_n k^n e^{ikz}
    \Biggl[
    \sum_{\ulA,\ulB}\olh_{\ulA\,\ulB}^{T}\,dx_{\ulA} dx_{\ulB}
    +2\sum_{\ulA}\olh_{y\ulA}\,dy\,dx_{\ulA}
    \nonumber\\
    &\phantom{-\frac{3k^4}{32}\,e^{ikz}\,2\mu}
    -\frac{n-2}{n-1}\olH_s\,dy^2
    +\frac{\olH_s}{n-1}\left(-dt^2+\sum_{\ull=1}^{n-3}dx_{\ull}^2\right)
    \Biggr],
\end{align}
with $c_4$ and $c_6$ taking the same values as for the black brane.

Crucially,~\eqref{eq:general-n-soliton-stress-tensor} is obtained from the black brane stress tensor~\eqref{eq:general-n-black-brane-stress-tensor} by the very same replacement that relates the two sets of master equations, namely~\eqref{eq:mapping_perts}, together with
\begin{equation}
    dt^2\leftrightarrow -dy^2\,,
    \qquad
    dt\, dy\leftrightarrow -dt\, dy\,,
    \qquad
    dt\, dx_{\ull}\leftrightarrow i\,dy\, dx_{\ull}\,,
    \label{eq:mapping-dx}
\end{equation}
in accordance with the double Wick rotation that maps the AdS soliton and black brane geometries into each other~\cite{Horowitz:1998ha}.
This is the stress tensor level confirmation that the master equations~\eqref{eq:master-tensor}, \eqref{eq:master-vector} and~\eqref{eq:master-scalar} descend from their black brane counterparts upon transforming $t\leftrightarrow i y$.

For concreteness, we provide explicit formulas for the holographic stress tensor of both the black brane and the soliton for $n=3$ in Section~\ref{sec:nequals3}. Corresponding expressions for $n=4$ and $n=5$ are given in Appendix~\ref{app:stress-tensor-free-energy-higher-n}.

%%%%%%%%%%%%%%%%%%%%%%%%%%%%%%
\section{Quadratic perturbations of the free energy and phase transition}\label{sec:free}

So far, we have only considered {\em linear} perturbations, as this is sufficient to compute the Love numbers.
To compute corrections to the free energy up to second order, we must also specify the {\em quadratic} boundary source.  
We shall use $\epsilon$ as a bookkeeping device to keep track of the order of the perturbations considered, so we write:
\begin{equation}
  \gamma_{\ulalpha\,\ulbeta} 
  =
  \eta_{\ulalpha\,\ulbeta} 
  + 
  \epsilon\,\delta^{(1)} \gamma_{\ulalpha\,\ulbeta}
  + 
  \epsilon^2\,\delta^{(2)} \gamma_{\ulalpha\,\ulbeta} 
  +
  \order{\epsilon^3} \,.
\label{eq:bdy_metric_pert}
\end{equation}
We denote $\delta^{(1)}\gamma_{\ulalpha\,\ulbeta}(z)=h_{\ulalpha\,\ulbeta}(z)=\olh_{\ulalpha\,\ulbeta}\cos(kz)$, considering real plane wave perturbations with wave number $k$, and we represent the quadratic perturbations by $\delta^{(2)}\gamma_{\ulalpha\,\ulbeta}(z)$. 
The same coordinate periods and subtraction prescription are imposed on both metric backgrounds. The second-order perturbation $\delta^{(2)} \gamma_{\ulalpha\,\ulbeta} $ is not completely determined by the first-order perturbation, as discussed in Appendix~\ref{app:ward-identities-second-order}.

%%%%%%%%%%%%%%%%%%%%%%%%%%%%%%

The renormalized Euclidean on-shell action determines the free energy, 
\begin{equation}
  \beta\,F[\gamma_{\ulalpha\,\ulbeta}]
  =
  I_{\mathrm{E,ren}} 
  =
  -i S_{L}[\gamma_{\ulalpha\,\ulbeta}]\Big|_{t=-i\tau}\,,
\label{eq:free_energy_action}
\end{equation}
where $S_L$ denotes the (Lorentzian) Einstein--Hilbert action with a negative cosmological constant added. 
The holographic dictionary provides the following relation between the expectation value of the renormalized holographic stress tensor and the functional derivative of the on-shell action~\cite{Balasubramanian:1999re}:
\begin{equation}
  \langle T^{\ulalpha\,\ulbeta} \rangle
  =
  \frac{2}{\sqrt{-\gamma}} \frac{\delta S_L}{\delta \gamma_{\ulalpha\,\ulbeta}}\,.
\label{eq:stress_tensor}
\end{equation}

Expanding around either background gives
\begin{equation}
  F
  =
  F^{(0)}
  +
  \epsilon \, F^{(1)}
  +
  \epsilon^2 \, F^{(2)}
  + \order{\epsilon^3},
\label{eq:free_energy_expansion}
\end{equation}
where the different terms are: 
\begin{eqnarray}
  F^{(0)} &=&
  F[\gamma_{\ulalpha\,\ulbeta}] \Big|_{\gamma=\eta}\,,
  \\
  F^{(1)} &=& \int d^nx \left.\frac{\delta F}{\delta\gamma_{\ulalpha\,\ulbeta}(\vec{x})}\right|_{\gamma=\eta} \delta^{(1)}\gamma_{\ulalpha\,\ulbeta}(\vec{x})\,,
  \\
  F^{(2)} &=& \frac{1}{2} \int\!\!\!\!\int d^nx \, d^nx' J^{\ulalpha\,\ulbeta,\ulgamma\,\uldelta}(\vec{x},\vec{x}') \, \delta^{(1)}\gamma_{\ulalpha\,\ulbeta}(\vec{x}) \delta^{(1)}\gamma_{\ulgamma\,\uldelta}(\vec{x}') 
  \nonumber\\
  &&
  + \int d^nx\,
  \left.\frac{\delta F}{\delta\gamma_{\ulalpha\,\ulbeta}(\vec{x})}\right|_{\gamma=\eta} \, \delta^{(2)}\gamma_{\ulalpha\,\ulbeta}(\vec{x})\,.
\label{eq:F2}
\end{eqnarray}
Here
\begin{equation}
  J^{\ulalpha\,\ulbeta,\ulgamma\,\uldelta}(\vec{x},\vec{x}') 
  = 
  \left.\frac{\delta^2 F}{\delta\gamma_{\ulalpha\,\ulbeta}(\vec{x}) \delta\gamma_{\ulgamma\,\uldelta}(\vec{x}')} \right|_{\gamma=\eta}\,,
\label{eq:second_functional_derivative}
\end{equation}
and $\vec{x}=\{\tau, z, x_{\ull}, y\}$, with $\ull=1,\dots,n-3$, includes all the boundary coordinates. 

Eqs.~\eqref{eq:free_energy_action} and~\eqref{eq:stress_tensor} imply that the first variation can be written as~\cite{Donos:2013cka}
\begin{equation}
  F^{(1)} = -\frac{1}{2\beta} \int d^nx \sqrt{-\eta} \, \langle T_{(0)}^{\ulalpha\,\ulbeta}(\vec{x}) \rangle \, \delta^{(1)}\gamma_{\ulalpha\,\ulbeta}(\vec{x})\,,
\end{equation}
where $\langle T_{(0)}^{\ulalpha\,\ulbeta}(\vec{x}) \rangle$ is the unperturbed expectation value of the renormalized (Lorentzian) holographic stress tensor. Note that we express final results in terms of Lorentzian quantities, even though at intermediate stages we use Euclideanized expressions, obtained by Wick rotation. 
For the plane wave perturbations we consider, see~\eqref{eq:pert_boundary_metric}, the integrand is oscillatory in the non-compact $z$ direction. To obtain a well-defined expression one can introduce an infrared cutoff $\Lambda_{IR}$ along this direction. Integrating over $z$, dividing by the corresponding volume, and taking the limit $\Lambda_{IR}\to\infty$, we find that the first variation of the free energy density averaged over the non-compact directions vanishes,
\begin{equation}
  \F^{(1)} = 0\,,
\label{eq:F1}
\end{equation}
both for the black brane and for the AdS soliton backgrounds, and irrespective of the number of additional homogeneous directions $x_{\ull}$.

Let us now consider the second variation~\eqref{eq:F2}.
Using the relation between the functional derivative of the free energy and the holographic stress tensor given by~\eqref{eq:free_energy_action} and~\eqref{eq:stress_tensor}, the rank-$4$ tensor appearing in the integrand of the first term can be written as
\begin{eqnarray}
  J^{\ulalpha\,\ulbeta,\ulgamma\,\uldelta}(\vec{x},\vec{x}') 
  &=&
  -\frac{1}{2\beta} \left. \frac{\delta}{\delta\gamma_{\ulgamma\,\uldelta}(\vec{x}')} \left[ \sqrt{-\gamma(\vec{x})} \langle T^{\ulalpha\,\ulbeta}(\vec{x}) \rangle \right] \right|_{\gamma=\eta}
  \nonumber\\
  &=&
  -\frac{\delta^{(n)}(\vec{x}-\vec{x}')}{4\beta} \sqrt{-\eta}\, \eta^{\ulgamma\,\uldelta}  \langle T_{(0)}^{\ulalpha\,\ulbeta}(\vec{x}) \rangle 
  -
  \frac{\sqrt{-\eta}}{2\beta} \left. \frac{\delta \langle  T^{\ulalpha\,\ulbeta}(\vec{x}) \rangle}{\delta\gamma_{\ulgamma\,\uldelta}(\vec{x}')}  \right|_{\gamma=\eta}\,.
\label{eq:second_functional_derivative3}
\end{eqnarray}
The first contribution in Eq.~\eqref{eq:second_functional_derivative3} yields a contact term. 
Let us focus on the second one. Lowering the indices and acting with the derivative on the inverse metrics also yields contact terms,
\begin{align}
 \frac{\delta\langle T^{\ulalpha\,\ulbeta}(\vec{x})\rangle}
 {\delta\gamma_{\ulgamma\,\uldelta}(\vec{x}')}
 =&\,
  \frac{\delta}{\delta\gamma_{\ulgamma\,\uldelta}(\vec{x}')} \left( \gamma^{\ulalpha\,\ulmu}(\vec{x}) \gamma^{\ulbeta\,\ulnu}(\vec{x}) \langle  T_{\ulmu\,\ulnu}(\vec{x}) \rangle \right) \nonumber\\
=&
 -\frac12\delta^{(n)}(\vec{x}-\vec{x}')
 \Big[\gamma^{\ulalpha\,\ulgamma}\langle T^{\uldelta\,\ulbeta}\rangle
 +\gamma^{\ulbeta\,\ulgamma}\langle T^{\ulalpha\,\uldelta}\rangle
 + \gamma^{\ulalpha\,\uldelta}\langle T^{\ulgamma\,\ulbeta}\rangle
 +\gamma^{\ulbeta\,\uldelta}\langle T^{\ulalpha\,\ulgamma}\rangle\Big]\nonumber\\
 & + \gamma^{\ulalpha\,\ulmu}\gamma^{\ulbeta\,\ulnu}
 \frac{\delta\langle T_{\ulmu\,\ulnu}(\vec{x})\rangle}
 {\delta\gamma_{\ulgamma\,\uldelta}(\vec{x}')}.\label{eq:varT_lower_index}
\end{align}
Contracting with the two linear metric perturbations in the first line of~\eqref{eq:F2}, we can express
\begin{flalign}
  &
  J^{\ulalpha\,\ulbeta,\ulgamma\,\uldelta}(\vec{x},\vec{x}') \, \delta^{(1)}\gamma_{\ulalpha\,\ulbeta}(\vec{x}) \delta^{(1)}\gamma_{\ulgamma\,\uldelta}(\vec{x}')
  =
  \delta^{(n)}(\vec{x}-\vec{x}') J_{\rm con}(\vec{x}) + J_{\rm non-con}(\vec{x},\vec{x}')\,,
\label{eq:Jcon_plus_Jnon}
\end{flalign}
where the contact term is
\begin{eqnarray}
  J_{\rm con} (\vec{x})
  &=&
  -\frac{\sqrt{-\eta}}{4\beta} \delta^{(1)}\gamma_{\ulalpha\,\ulbeta} \, \delta^{(1)}\gamma_{\ulgamma\,\uldelta} 
  \left( \eta^{\ulgamma\,\uldelta} \langle T_{(0)}^{\ulalpha\,\ulbeta} \rangle - 4 \eta^{\ulalpha\,\ulgamma} \langle T_{(0)}^{\ulbeta\,\uldelta} \rangle
  \right)\,,
\end{eqnarray}
while the non-contact contribution takes the form
\begin{flalign}
  &
  J_{\rm non-con}(\vec{x},\vec{x}')
  =
  -\frac{\sqrt{-\eta}}{2\beta} \delta^{(1)}\gamma_{\ulalpha\,\ulbeta} (\vec{x}) \, \delta^{(1)}\gamma_{\ulgamma\,\uldelta} (\vec{x}') \, 
  \eta^{\ulalpha\,\ulmu} \eta^{\ulbeta\,\ulnu} \frac{\delta \langle  T_{\ulmu\,\ulnu}(\vec{x}) \rangle}{\delta\gamma_{\ulgamma\,\uldelta}(\vec{x}')} \,.
\label{eq:J_non-con}
\end{flalign}
Summing up all terms yields
\begin{flalign}
\label{eq:sum_tot_F}
  &
  F^{(2)}
  =
  F^{(2)}_{\rm con,1} + F^{(2)}_{\rm con,2} + F^{(2)}_{\rm non-con}\,,
\end{flalign}
where
\begin{flalign}
  &
  F^{(2)}_{\rm con,1} 
  =
  \frac{1}{2} \int d^nx \, J_{\rm con}(\vec{x})\,, 
  \\
  &F^{(2)}_{\rm con,2} 
  =
  - \frac{1}{2\beta} \int d^nx \sqrt{-\eta} \, \langle T_{(0)}^{\ulalpha\,\ulbeta}(\vec{x}) \rangle \, \delta^{(2)}\gamma_{\ulalpha\,\ulbeta}(\vec{x})\,,
\label{eq:F2_con2_integral}
\end{flalign}
while the third contribution is the non-contact term descending from derivatives of the renormalized stress tensor and containing both local background-dependent terms and Love number contributions,
\begin{flalign}
\label{eq:F2_non_con_integral}
  &
  F^{(2)}_{\rm non-con} 
  =
  \frac{1}{2} \int\!\!\!\! \int d^nx \, d^nx' \, J_{\rm non-con}(\vec{x},\vec{x}')\,.
\end{flalign}
As with the first-order variation, $F^{(2)}$ is formally infinite but we can introduce an infrared cutoff $\Lambda_{IR}$ to regulate the integrals and take the limit $\Lambda_{IR}\to\infty$ afterwards, thus obtaining finite results for the second-order variation of the free energy density averaged over the non-compact directions, 
\begin{flalign}
  &
  \F^{(2)}
  =
  \F^{(2)}_{\rm con,1} + \F^{(2)}_{\rm con,2} + \F^{(2)}_{\rm non-con}\,.
\label{eq:curlyF2}
\end{flalign}

All formulas obtained in this section up to now are valid for general dimension $n\geq3$. 

To study the soliton-brane phase transition we are interested in evaluating the difference $\Delta\F^{(2)}=\F^{(2)}_b - \F^{(2)}_s$. In the remaining part of this section, we give a result for $\Delta\F^{(2)}$ that applies to boundary dimensions $3\leq n \leq 7$. Detailed calculations are shown in Appendix \ref{app:higher_n}. As with the results of Section~\ref{sec:HoloST}, we expect that this formula is valid for arbitrary $n\geq3$. Note that, for even $n$, the logarithmic contributions drop out of $\Delta\F^{(2)}$, since they amount to a uniform shift of the Love numbers.

For $n\geq 3$, the quadratic free energy density difference at the undeformed critical point, where $\beta=L$, $\mu_b=\mu_s\equiv\mu=(4\pi/(nL))^n$ and
$\lambda_j^b=\lambda_j^s\equiv\lambda_j$, is
\begin{equation}
    \Delta\F^{(2)}
    =
    \F_b^{(2)}-\F_s^{(2)}
    =
    -\frac{nLR^{n-1}}{256\pi G}
    \left[
    \mu \D_n
    +\frac{2}{n-2}\frac{\lambda_0-\lambda_2}{R^n}\mathcal{Y}_n
    +4\frac{\lambda_2-\lambda_1}{R^n}\mathcal{X}_n
    \right]\,,
    \label{eq:deltaF-higher-n}
\end{equation}
where we have defined
\begin{align}
    \D_n
    &=
    3(\olh_{tt}^2-\olh_{yy}^2)-4\mathcal{X}_n
    +8(\olq_{tt}+\olq_{yy})\,,
    \\
    \mathcal{X}_n
    &=
    \sum_{\ull=1}^{n-3}
    \left(\olh_{t\ull}^2
    +\olh_{y\ull}^2\right)\,,
    \\
    \mathcal{Y}_n
    &=
    (\olh_{tt}+\olh_{yy})
    \left[(n-3)(\olh_{tt}-\olh_{yy})
    + 2 \sum_{\ull=1}^{n-3}\olh_{\ull\,\ull}\right]\,.
\end{align}
Both $\mathcal{X}_n$ and $\mathcal{Y}_n$ vanish identically for $n = 3$, where the sums over $\ull$ are empty. The dependence on the Love numbers is only present for $n\geq4$. The reason for this is that, unlike the $n=3$ case, the same boundary source can couple to different channels in the two geometries. 
For instance, the component $h_{t\ull}$ transforms as a vector in the brane background but as a tensor in the soliton geometry. Hence, $\olh_{t\ull}^{\,2}$ appears in the expression for $\F_b^{(2)}$ multiplied by $\lambda_1^b$, whereas it appears in $\F_s^{(2)}$ multiplied by $\lambda_2^s$. This explains the factor $(\lambda_2-\lambda_1)$ in the free energy difference. 
The same applies to the diagonal sources, which can couple to either the scalar or the tensor channel, yielding the factor $(\lambda_0-\lambda_2)$ in $\Delta\mathcal F^{(2)}$. 
As it happens, there is no perturbation component $h_{\ulalpha\,\ulbeta}$ transforming as a vector in one background and as a scalar in the other geometry, which explains the absence of terms proportional to $(\lambda_1-\lambda_0)$ in Eq.~\eqref{eq:deltaF-higher-n}.

In conclusion, the equality of the Love numbers at the unperturbed critical point does not guarantee their cancellation in the free energy difference.

%%%%%%%%%%%%%%%%%%%%%%%%%%%%%%%%%%%
\section{Application to a  \texorpdfstring{$(2+1)$}{(2+1)}-dimensional boundary}
\label{sec:nequals3}

As a concrete application of the previous results, we now particularize to $n=3$. The explicit results for $n=4$ and $n=5$ are relegated to Appendix~\ref{app:stress-tensor-free-energy-higher-n}.

The renormalized holographic stress tensor for the AdS$_4$ black brane is given by Eq.~\eqref{eq:general-n-black-brane-stress-tensor} at $n=3$,
\begin{eqnarray}
  \frac{8\pi G}{R^2}\, 
  \langle T_{\ulalpha\,\ulbeta} \rangle_b\,
  dx^{\ulalpha}dx^{\ulbeta}
  &=& \frac{\mu_{b}}{2} 
     \bigl(2dt^{2}+dz^{2}+dy^{2}\bigr)
   \;+\; 2\olh_{ty}\,dt\,dy\, e^{ikz}\,
     \frac{3}{2}\!\left(\frac{\lambda^{\,b}_1}{R^{3}}+\frac{\mu_{b}}{3}\right)
   \nonumber\\
  &+&
    \frac{3}{4}\,\olH_b\, dt^{2}\, e^{ikz}\!
     \left(\frac{\lambda^{\,b}_0}{R^{3}}-\frac{\mu_{b}}{2}\right)
   \;+\; \frac{3}{4}\,\olH_b\, dy^{2}\, e^{ikz}\!
     \left(\frac{\lambda^{\,b}_0}{R^{3}}+\frac{\mu_{b}}{6}\right)
    \nonumber\\
  &+&
    \frac{\mu_{b}}{4}\,\olh_{tt}\, e^{ikz}
     \bigl(2dt^{2}+dz^{2}+dy^{2}\bigr)
   \;+\; \frac{\mu_{b}}{2}\,\olh_{tt}\, dz^{2}\, e^{ikz}\,,
  \label{eq:T-brane4}
\end{eqnarray}
where $\olH_b=\olh_{tt}+\olh_{yy}$ and $\mu_{b}=v_{h}^{-3}$.
For the AdS$_4$ soliton instead, taking into account that $\olH_s \equiv -\olh_{tt}-\olh_{yy}$ from~\eqref{eq:Hs-soliton} and recalling that $\mu_{s}=v_{0}^{-3}$, we find from~\eqref{eq:general-n-soliton-stress-tensor} at $n=3$,
\begin{eqnarray}
  \frac{8\pi G}{R^2}\, 
  \langle T_{\ulalpha\,\ulbeta} \rangle_s\,
  dx^{\ulalpha}dx^{\ulbeta}
  &=& 
  \frac{\mu_{s}}{2}\bigl(-dt^{2}+dz^{2}-2dy^{2}\bigr)
    \;+\;   
    2\olh_{ty}\,dt\,dy\, e^{ikz}\,
     \tfrac{3}{2}\!\left(\frac{\lambda^{\,s}_1}{R^{3}}+\frac{\mu_{s}}{3}\right)
   \nonumber\\
  &-&
   \frac{3}{4}\,\olH_s\, dt^{2}\, e^{ikz}\!
     \left(\frac{\lambda^{\,s}_0}{R^{3}}+\frac{\mu_{s}}{6}\right)
  \;-\;
   \frac{3}{4}\,\olH_s\, dy^{2}\, e^{ikz}\!
     \left(\frac{\lambda^{\,s}_0}{R^{3}}-\frac{\mu_{s}}{2}\right)
   \nonumber\\
  &+&
    \frac{\mu_{s}}{4}\,\olh_{yy}\, e^{ikz}
    \bigl(dt^{2}-dz^{2}+2dy^{2}\bigr)
    \;-\;
    \frac{\mu_{s}}{2}\,\olh_{yy}\, dz^{2}\, e^{ikz}\,.
  \label{eq:T-sol4}
\end{eqnarray}
The AdS soliton background displays the negative Casimir energy characteristic of the confining vacuum, $\langle T^{(0)}_{tt} \rangle_s = -\mu_{s}R^2/(16\pi G)$, in contrast with the result for the black brane (associated to the deconfined phase), which has $\langle T^{(0)}_{tt} \rangle_b = \mu_{b}R^2/(8\pi G)$.

We can now evaluate the quadratic corrections to the free energy, \eqref{eq:curlyF2}. The first geometrical contact contribution is
\begin{eqnarray}
  \F^{(2)}_{\rm con,1} 
  &=&
  -\lim_{\Lambda_{IR}\to\infty}\frac{1}{16\beta\Lambda_{IR}} 
  \int_0^\beta d\tau 
  \int_0^L dy
  \int_{-\Lambda_{IR}}^{\Lambda_{IR}} dz \, \delta^{(1)}\gamma_{\ulalpha\,\ulbeta} \,  \delta^{(1)}\gamma_{\ulgamma\,\uldelta} 
  \left( \eta^{\ulgamma\,\uldelta} \langle T_{(0)}^{\ulalpha\,\ulbeta} \rangle -
  4 \eta^{\ulalpha\,\ulgamma} \langle T_{(0)}^{\ulbeta\,\uldelta} \rangle
  \right)
  \nonumber\\
  &=&
  -\frac{L}{16} 
  \overline{h}_{\ulalpha\,\ulbeta} \overline{h}_{\ulgamma\,\uldelta} \left( \eta^{\ulgamma\,\uldelta} \langle T_{(0)}^{\ulalpha\,\ulbeta} \rangle -
  4 \eta^{\ulalpha\,\ulgamma} \langle T_{(0)}^{\ulbeta\,\uldelta} \rangle \right)\,,
\end{eqnarray}
where in the last equality we have used $\delta^{(1)}\gamma_{\ulalpha\,\ulbeta}=\olh_{\ulalpha\,\ulbeta}\cos(kz)$, the fact that $T_{(0)}$ is $z$-independent, and
\begin{equation}
\lim_{\Lambda_{IR}\to\infty}
\frac{1}{2\Lambda_{IR}}
\int_{-\Lambda_{IR}}^{\Lambda_{IR}} dz \cos^2(kz) = \frac{1}{2}\,.
\end{equation}
The black brane and soliton unperturbed stress tensors can be read from~\eqref{eq:T-brane4} and~\eqref{eq:T-sol4}, respectively.
Therefore, for the black brane, $\F^{(2)}_{\rm con,1} $ evaluates to
\begin{flalign}
    \F^{(2)}_{\rm con,1,b}  = 
    -\frac{\mu_b L R^2}{256 \pi G}
    \left( 6\olh_{tt}^2 + \olh_{tt}\olh_{yy} - 3\olh_{yy}^2 - 4\olh_{ty}^2 \right)\,,
\end{flalign}
whereas for the soliton the result is 
\begin{flalign}
    \F^{(2)}_{\rm con,1,s}  = 
    -\frac{\mu_s L R^2}{256 \pi G}
    \left( 6\olh_{yy}^2 + \olh_{tt}\olh_{yy} - 3\olh_{tt}^2 - 4\olh_{ty}^2 \right)\,.
\end{flalign}
In writing these expressions, we are assuming the gauge has been partially fixed so that the only non-vanishing components of $\olh_{\ulalpha\,\ulbeta}$ are $\olh_{tt}$, $\olh_{yy}$, $\olh_{ty} = \olh_{yt}$, as discussed in section~\ref{sec:response}.

Next we consider $\F^{(2)}_{\rm con,2}$. To compute this contribution we need to first obtain $\delta^{(2)}\gamma_{\ulalpha\,\ulbeta}$. This, in turn, is determined by
\begin{equation}
    \delta^{(2)}\gamma_{\ulalpha\,\ulbeta}(z)
    = \lim_{v\to0}\frac{v^2}{R^2} \delta^{(2)}g_{\ulalpha\,\ulbeta}(v,z)\,,
\end{equation}
where
\begin{equation}
  g_{\ulalpha\,\ulbeta} 
  =
  \eta_{\ulalpha\,\ulbeta} + \epsilon\,\delta^{(1)} g_{\ulalpha\,\ulbeta} + \epsilon^2\,\delta^{(2)} g_{\ulalpha\,\ulbeta} +\order{\epsilon^3} \,.
\end{equation}
Given our choice~\eqref{eq:pert} for the first-order perturbation,
\begin{equation}
  \delta^{(1)}g_{\ulalpha\,\ulbeta} = \frac{R^{2}}{v^{2}}\, h_{\ulalpha\,\ulbeta}(v)\, e^{\,i k z}\,,
\end{equation}
the second-order perturbation, $\delta^{(2)} g_{\ulalpha\,\ulbeta}$, is not arbitrary. Instead, it must solve the second-order perturbed Einstein equations, which end up having a homogeneous part of exactly the same form as the linearized Einstein equations, but with a source term that is quadratic in the first-order perturbation, $\delta^{(1)} g_{\ulalpha\,\ulbeta}$ \cite{Iteanu:2024dvx, Pani:2025qxs, Pan:2024bon}. In fact, its dependence on $z$ is fixed to precisely three possible modes resulting from the combination of the two modes of momentum $+k$ and/or $-k$ of the linear perturbations. These can be combined to form a homogeneous part and an oscillatory mode with the wavelength halved: 
\begin{equation}
  \delta^{(2)}g_{\ulalpha\,\ulbeta} = \frac{R^{2}}{v^{2}}\left( q_{\ulalpha\,\ulbeta}(v) + p_{\ulalpha\,\ulbeta}(v)\, e^{\,2i k z}\right)\,.
\end{equation}
Thus,
\begin{equation}
  \delta^{(2)}\gamma_{\ulalpha\,\ulbeta}
  =
  q_{\ulalpha\,\ulbeta}(0) + p_{\ulalpha\,\ulbeta}(0) e^{2ikz}\,.
\end{equation}
Plugging this into Eq.~\eqref{eq:F2_con2_integral}, realizing that the oscillatory piece does not contribute to the integral in $z$, and defining $q_{\ulalpha\,\ulbeta}(0)\equiv \overline{q}_{\ulalpha\,\ulbeta}$, we get
\begin{eqnarray}
  \F^{(2)}_{\rm con,2} 
  &=&
  -\lim_{\Lambda_{IR}\to\infty}\frac{1}{4\beta\Lambda_{IR}} 
  \int_0^\beta d\tau 
  \int_0^L dy
  \int_{-\Lambda_{IR}}^{\Lambda_{IR}} dz \, \langle T_{(0)}^{\ulalpha\,\ulbeta} \rangle \,\overline{q}_{\ulalpha\,\ulbeta}
  \nonumber\\
  &=&
  -\frac{L}{2} 
  \langle T_{(0)}^{\ulalpha\,\ulbeta} \rangle \,\overline{q}_{\ulalpha\,\ulbeta}\,.
\end{eqnarray}
The radial gauge-fixing of the previous section applies equally to the second-order perturbation except that the residual gauge freedom does not allow to eliminate $\olq_{zz}$, in general. Specifically, the only non-vanishing independent components of $\olq_{\ulalpha\,\ulbeta}$ are $\olq_{tt}$, $\olq_{yy}$, $\olq_{ty}$, and $\olq_{zz}$.

For the non-contact, finite-periodicity, single-mode term, we compute the corresponding contribution to the perturbed stress-energy tensor according to~\eqref{eq:J_non-con},
\begin{equation}
\label{eq:deltaT_deltag}
    \frac{\delta \langle  T_{\ulmu\,\ulnu}(\vec{x}) \rangle}{\delta\gamma_{\ulgamma\,\uldelta}(\vec{x}')} =\delta(\tau-\tau') \delta(y-y')
    e^{i k(z-z')} \frac{k}{2\pi} C_{\ulmu\,\ulnu}^{\ulgamma\,\uldelta}(k)\,,
\end{equation}
where
\begin{equation}
\label{eq:C_EFCD}
    C_{\ulmu\,\ulnu}^{\ulgamma\,\uldelta}(k) = \frac{\partial \langle T_{\ulmu\,\ulnu}(\vec{x}) \rangle}{\partial \olh_{\ulgamma\,\uldelta}} e^{-ikz}
\end{equation}
are the coefficients of the linear response, stripped of their oscillatory dependence.
Note that the Love numbers only enter the non-contact terms, which reflects the fact that only those are derived from the two-point function of the stress tensor.

Given the stress tensor for the AdS$_4$ black brane~\eqref{eq:T-brane4}, we can evaluate the non-contact part of the second variation of the free energy by inserting Eqs.~\eqref{eq:J_non-con}, \eqref{eq:deltaT_deltag}, \eqref{eq:C_EFCD} and \eqref{eq:T-brane4} in~\eqref{eq:F2_non_con_integral}:
\begin{flalign}
    \F^{(2)}_{\rm non-con,b}  = 
    -\frac{L R^2}{256 \pi G}
    \frac{\mu_b}{2}
    \left( \olh_{tt}^2 + \olh_{yy}^2 - 8 \olh_{ty}^2 \right)
    -\frac{L R^2}{256 \pi G} \left(
    \frac{3 \lambda^{\,b}_0}{R^3}
    \olH_b^2 - \frac{12 \lambda^{\,b}_1}{R^3} \olh_{ty}^2 \right)
    \,,
\end{flalign}
where $\olH_b = \olh_{tt} + \olh_{yy}$. 
Similarly, for the AdS$_4$ soliton we obtain
\begin{flalign}
    \F^{(2)}_{\rm non-con,s}  = 
    -\frac{L R^2}{256 \pi G}
    \frac{\mu_s}{2}
    \left( \olh_{tt}^2 + \olh_{yy}^2 - 8 \olh_{ty}^2 \right)
    -\frac{L R^2}{256 \pi G} \left(
    \frac{3 \lambda^{\,s}_0}{R^3}
    \olH_s^2 - \frac{12 \lambda^{\,s}_1}{R^3} \olh_{ty}^2 \right)
    \,,
\end{flalign}
where $\olH_s = - \olh_{tt} - \olh_{yy}$.

Combining the previous expressions for the second-order corrections to the free energy density, for the AdS$_4$ black brane we find 
\begin{eqnarray}
    \F^{(2)}_b(\olh,\olq;\mu_b)
    &=&
    -\frac{L R^2}{256 \pi G}
    \Big\{
        \mu_b\left(B_b+8Q_b\right)
        +
        \frac{3\lambda^{\,b}_0}{R^3}\,\olH_b^{\,2}
        -
        \frac{12\lambda^{\,b}_1}{R^3}\,\olh_{ty}^2
    \Big\}\,,
    \label{eq:quadFbrane}
\end{eqnarray}
where
\begin{equation}
    B_b
    =
    \frac{13}{2}\olh_{tt}^2
    +
    \olh_{tt}\olh_{yy}
    -
    \frac{5}{2}\olh_{yy}^2
    -
    8\olh_{ty}^2\,,
\label{eq:Bb}
\end{equation}
and
\begin{equation}
    Q_b
    =
    2\olq_{tt}
    +
    \olq_{zz}
    +
    \olq_{yy}\,.
\label{eq:Qb}
\end{equation}
Similarly, the second-order corrections to the free energy density of the soliton are
\begin{eqnarray}
    \F^{(2)}_s(\olh,\olq;\mu_s)
    &=&
    -\frac{L R^2}{256 \pi G}
    \Big\{
        \mu_s\left(B_s+8Q_s\right)
        +
        \frac{3\lambda^{\,s}_0}{R^3}\,\olH_s^{\,2}
        -
        \frac{12\lambda^{\,s}_1}{R^3}\,\olh_{ty}^2
    \Big\}\,,
\label{eq:quadFsoliton}
\end{eqnarray}
where
\begin{equation}
    B_s
    =
    -\frac{5}{2}\olh_{tt}^2
    +
    \olh_{tt}\olh_{yy}
    +
    \frac{13}{2}\olh_{yy}^2
    -
    8\olh_{ty}^2\,,
\end{equation}
and
\begin{equation}
    Q_s
    =
    -\olq_{tt}
    +
    \olq_{zz}
    -
    2\olq_{yy}\,.
\end{equation}
In Appendix~\ref{app:ward-identities-second-order} we check that the combinations $\left(B_b+8Q_b\right)$ and $\left(B_s+8Q_s\right)$ are gauge invariant. Since $\olH_b$, $\olH_s$ and $\olh_{ty}$ are also independently gauge-invariant quantities, the second-order corrections to the free energy density above are unaffected by residual gauge transformations, as they should.

Now that we have the free energy corrections to each of the two competing phases, we can determine the thermodynamically preferred phase by computing their free energy difference. Recall that the result for the (unperturbed) free energy of the AdS soliton and black brane were already given explicitly in Section \ref{sec:setup}. Precisely at the phase transition one has
\begin{equation}
\F^{(0)}_s=\F^{(0)}_b\,.
\end{equation}
Moreover, we have seen in Eq.~\eqref{eq:F1} that the first-order corrections to the free energy density of both geometries vanish. Thus, at the critical point of the phase transition, the quadratic perturbations determine the dominant phase.

Incorporating all previous results evaluated at the unperturbed critical point, defining $\mu$ to be the common value $\mu_b=\mu_s$ in this case, noting that $\overline{H}_s = -\overline{H}_b$, and using \eqref{eq:equal_TLNs}, finally yields
\begin{flalign}
    \Delta \F^{(2)}
    &= 
    \F^{(2)}_b(\olh,\olq;\mu_b) - \F^{(2)}_s(\olh,\olq;\mu_s)
    =
    -\frac{3 \mu L R^2}{256 \pi G}
    \Big\{
        3(\olh_{tt}^2-\olh_{yy}^2) + 8(\olq_{tt}+\olq_{yy})
    \Big\}\,.
\label{eq:DeltaF_final}
\end{flalign}
This result matches Eq. \eqref{eq:deltaF-higher-n} when $n=3$ and informs us about which phase is favored under a given boundary perturbation parametrized by $\olh_{tt}, \olh_{yy}, \olq_{tt}, \olq_{yy}$. 

The fact that the Love numbers of the AdS$_4$ soliton and the AdS$_4$ black brane are precisely equal implies that, when subtracting their free energy densities at the critical point, and up to quadratic order, the result is independent of the Love numbers. In particular, it exactly matches what would be obtained from local thermodynamics expectations, i.e., taking the homogeneous free energy \eqref{eq:diff_F_bkg}, allowing small oscillations in $z$ for the proper lengths of the two circles in the $\tau$ and $y$ directions, and then averaging over $z$. As we saw in Section~\ref{sec:free}, this is a particular feature of $n=3$ and does not generalize to higher $n$.

%%%%%%%%%%%%%%%%%%%%%%%%%%%%%%%%%%%%%
\subsection{Phase selection and shift of the critical temperature}
\label{sec:temperature-shift}

The quadratic free energy density difference \eqref{eq:DeltaF_final} determines not only the preferred phase at the undeformed transition temperature, but can also be used to compute the perturbative shift of the critical temperature. 
Since below we will be interested in determining corrections to the critical temperature, we shall denote from now on the unperturbed critical temperature \eqref{eq:Tc}  by  $T_{c}^{(0)}=1/L$.
Throughout this discussion, we compare the black brane and soliton with identical boundary sources, keeping $L$, $k$, and the complete boundary metric family fixed when varying the temperature.

At $T_{c}^{(0)}=1/L$, the quadratic free energy density difference takes the form \eqref{eq:DeltaF_final}
\begin{equation}
 \Delta\F^{(2)}(T_{c}^{(0)})
 =-\frac{3\mu L R^2}{256\pi G} \D_3\,,
 \qquad
 \D_3 =3(\olh_{tt}^2-\olh_{yy}^2)
   +8(\olq_{tt}+\olq_{yy})\,,
 \label{eq:DeltaF-cell}
\end{equation}
where the dependence on the critical temperature follows from $\mu = (4 \pi T^{(0)}_c /3)^3$. Positive $\D_3$ therefore favors the black brane at $T_{c}^{(0)}$, while negative $\D_3$ favors the soliton. Inspection shows that $\D_3$ does not have a definite sign.

Similar to \eqref{eq:free_energy_expansion}, we expand the critical temperature around $T_c^{(0)}$,
\begin{equation}
  T_c
  =
  T_c^{(0)}
  +
  \epsilon \, T_c^{(1)}
  +
  \epsilon^2 \, T_c^{(2)}
  + \order{\epsilon^3}\,.
\label{eq:T_expansion}
\end{equation}
Demanding that $\Delta \F (T_{c})=0$, imposes at first order that $T_c^{(1)}=0$, given that $\Delta \F^{(1)}$ also vanishes. Extending to second order in $\epsilon$, we find 
\begin{equation}
 T_c^{(2)}  = - 
 \frac{\Delta\F^{(2)}(T_{c}^{\left(0 \right)})}
      {\partial_T\Delta\F^{(0)}(T_{c}^{(0)})} = \frac{\Delta\F^{(2)}(T_{c}^{(0)})}
      {\Delta {\cal S}^{(0)}(T_{c}^{(0)})}\,,
 \label{eq:critical_temperature_shift}
\end{equation}
where in the last step we have used the definition of the entropy density, ${\cal S}=-\partial_T \F$. 
At leading order in $\epsilon$, the soliton entropy density vanishes, see Eq. \eqref{eq:diff_F_bkg}.
For the black brane,
$\F_b^{(0)}=-\mu_b L R^2/(16\pi G)$ and
$\mu_b=(4\pi T/3)^3$, so
\begin{equation}
 {\cal S}_b^{(0)}
 =-\left.\frac{\partial\F_b^{(0)}}{\partial T}\right|_{L \text{ fixed}}
 =\frac{L R^2}{16\pi G} \frac{\partial \mu_b}{\partial T}
 =\frac{3 L R^2\mu_b}{16\pi G T}\,.
\end{equation}
Since the zeroth order free energy of the soliton is independent of $T$ we get, at the unperturbed critical temperature ($\mu_b=\mu$),
\begin{equation}
 T_{c}^{(0)}\Delta {\cal S}^{(0)}(T_{c}^{(0)})
 =\frac{3 L R^2\mu}{16\pi G}\,.
\end{equation}
Consequently, the relative change in the critical temperature is:
\begin{equation}
 \frac{\Delta T_c}{T_c^{(0)}} \equiv
 \frac{T_c-T_{c}^{(0)}}{T_{c}^{(0)}}
 =\epsilon^2 \frac{\Delta\F^{(2)}(T_{c}^{(0)})}
      {T_{c}^{(0)} \Delta {\cal S}^{(0)}(T_{c}^{(0)})}
 =-\frac{\epsilon^2}{16}{\D}_3
 +\order{\epsilon^3}.
 \label{eq:critical_shift}
\end{equation}
This result applies to the first-order transition, for which
$\Delta {\cal S}^{(0)}$ is nonzero. The absence of an explicit $k$ dependence follows from the exact cancellation between the brane and soliton Love numbers; it does not require a small-$k$ approximation, but this is a special feature of $n=3$. In any case, the perturbative expansion is taken at fixed finite $k$. 

Given that \eqref{eq:critical_shift} is $k$-independent, it must agree with its $k\to0$ limit. Thus, one concludes that the critical temperature shift is a purely hydrostatic effect when $n=3$.\footnote{We thank R. Emparan for pointing this out to us.} The same simplification will not occur for $n \geq 4$, in which case the expression for $\Delta\F^{(2)}$, Eq. \eqref{eq:deltaF-higher-n}, depends explicitly on the Love numbers, and therefore indirectly on $k$.

%%%%%%%%%%%%%%%%%%%%%%%%%%%%%%%%%%%%%
\subsection{\texorpdfstring{AdS$_4$}{AdS4} black brane free energy dependence on boundary spatial geometry}
\label{sec:SpatialDeformations}

Equation~\eqref{eq:quadFbrane} determines the change in the black brane free energy under small plane wave deformations of the $(2+1)$-dimensional boundary of AdS$_4$. Precisely this setting was studied in Ref.~\cite{Cheamsawat:2018geometry}, so we can perform a comparison. That work pointed out that quadratic scalar perturbations of arbitrary wavelength always decrease the free energy at fixed spatial volume. In this section we show that our formula agrees exactly with their result once volume changes are properly taken into account. In doing so, we unveil how scalar Love numbers are encoded in the findings of~\cite{Cheamsawat:2018geometry}. Moreover, we also explore the effects of vector perturbations, which were not considered in their analysis.

We start by noting that a deformation of the boundary in general changes the amount of space available to the plasma. Since Ref.~\cite{Cheamsawat:2018geometry} compares deformed and flat geometries at
equal spatial volume, we subtract from the free energy~\eqref{eq:quadFbrane} the contribution generated by this change of volume.

Focusing first on the scalar perturbations, we begin by Weyl-rescaling our metric \eqref{eq:bdy_metric_pert} to the ultrastatic gauge,
\begin{equation}
    \gamma'_{\ulalpha\,\ulbeta} =-dt^2+\frac{\gamma_{yy}}{-\gamma_{tt}}dy^2+\frac{\gamma_{zz}}{-\gamma_{tt}}dz^2\,,
\label{eq:metric_ultrastatic_scalar}
\end{equation}
and computing the spatial volume
\begin{equation}
    \text{Vol}=\int dy\,dz\sqrt{\det \gamma'_{ij}}\,.
\label{eq:spatial_volume}
\end{equation}
The integral over $y$ yields a factor of $L$, since the Jacobian only depends on $z$.
In the case of scalar perturbations, we have
\begin{flalign}
    \sqrt{\det \gamma'_{ij}} 
    = & 1+\epsilon\left(\overline{h}_{tt}+\frac{1}{2}\overline{h}_{yy}\right)\cos(kz)
      \nonumber\\
    & + \epsilon^{2}\left[\overline{q}_{tt}+\frac{1}{2}\overline{q}_{yy}+\frac{1}{2}\overline{q}_{zz}+\left(\overline{h}_{tt}^{2}+\frac{1}{2}\overline{h}_{tt}\overline{h}_{yy}-\frac{1}{8}\overline{h}_{yy}^{2}\right)\cos^{2}(kz)\right] + \mathcal{O}(\epsilon^3)\,,
\label{eq:rho_scalar}
\end{flalign}
and performing the integral~\eqref{eq:spatial_volume} over $z$
with an IR cutoff, as before, we get
\begin{flalign}
    \text{Vol}_\text{scalar} = L + \epsilon^{2} L \left[\overline{q}_{tt}+\frac{1}{2}\overline{q}_{yy}+\frac{1}{2}\overline{q}_{zz} + \left(\frac{1}{2}\overline{h}_{tt}^{2}+\frac{1}{4}\overline{h}_{tt}\overline{h}_{yy}-\frac{1}{16}\overline{h}_{yy}^{2}\right)\right] + \mathcal{O}(\epsilon^{3})\,.
\label{eq:Vol_final}
\end{flalign}
The difference $\Delta\text{Vol}$ between the volume of the deformed geometry and flat space is thus of order $\epsilon^2$, and so its contribution to the change in free energy
is also quadratic,
\begin{equation}
    \mathcal{F}_{\text{Vol, scalar}}^{(2)}=-p\,\Delta\text{Vol}_\text{scalar}=-\frac{\mu_b LR^{2}}{16\pi G}\left[\overline{q}_{tt}+\frac{1}{2}\overline{q}_{yy}+\frac{1}{2}\overline{q}_{zz}+\left(\frac{1}{2}\overline{h}_{tt}^{2}+\frac{1}{4}\overline{h}_{tt}\overline{h}_{yy}-\frac{1}{16}\overline{h}_{yy}^{2}\right)\right]\,,
\label{eq:F_vol_contribution_scalar}
\end{equation}
with $p$ being the background pressure, read from the stress tensor \eqref{eq:T-brane4}.
Subtracting this result from the scalar part of the free energy~\eqref{eq:quadFbrane}, 
\begin{equation}
    \F^{(2)}_{b,\, \text{scalar}} - \F_{\text{Vol, scalar}}^{(2)}
    =
    -\frac{3LR^{2}}{256\pi G}\left(\frac{\lambda_{0}^{b}}{R^{3}}-\frac{\mu_b}{2}\right)\overline{H}_b^{\,2}\,.
\label{eq:F_vol_free_scalar}
\end{equation}
This result agrees with the free energy variation obtained in \cite{Cheamsawat:2018geometry} and shows that, at fixed volume, the scalar perturbations always lead to a decrease in the free energy, since the combination within parenthesis on the right-hand side is positive for all $k>0$, as found in \cite{Emparan:2017qxd}.
In fact, we are able to map exactly the brane scalar Love number $\lambda_0^{b}(k,T)$ to the quantity $a(k,T)/(c_T^{\textrm{(holo)}} k^3)$ defined in \cite{Cheamsawat:2018geometry}, which specifies the quadratic variation of the free energy difference from flat space.\footnote{The exact relation is 
\[
\frac{\lambda_{0}}{R^{3}}=\mu\left(\frac{1}{2}+\frac{u_{3}}{6}\right)\,,
\]
where $a(k,T)$ is expressed in terms of $u_3$ according to Eq.~(51) of \cite{Cheamsawat:2018geometry}. Using this relation, the results shown in their Fig. 1 are precisely mapped into the plot in the right-hand panel of Fig. 2 of \cite{Emparan:2017qxd}.}

Now we adapt the previous calculation to the vector sector. In this case, since $\gamma_{tt}=-1$, no Weyl rescaling is needed, but the metric is now stationary rather than static. Completing the square,
\begin{equation}
     \gamma_{\ulalpha\,\ulbeta}=-(dt-\gamma_{ty}dy)^2+(1+\gamma^2_{ty})dy^2+dz^2\,,
\label{eq:metric_ultrastatic_vector}
\end{equation}
and recognizing that the first term is the proper time of observers at rest in the plasma's frame, the spatial volume is measured by the remaining part of the metric.

Starting from \eqref{eq:spatial_volume} and following the same steps as before we thus obtain the volume contribution to the free energy,
\begin{equation}
    \mathcal{F}_{\text{Vol, vector}}^{(2)} = -\frac{\mu_b LR^{2}}{64\pi G}\overline{h}_{ty}^2\,.
\end{equation}
Subtracting this result from the vector part of the free energy correction \eqref{eq:quadFbrane}, we find
\begin{equation}
     \F^{(2)}_{b,\, \text{vector}}-\mathcal{F}_{\text{Vol, vector}}^{(2)}
     =
     \frac{3LR^2}{64\pi G}\left(\mu_b+\frac{\lambda_1^b}{R^3}\right)\overline{h}_{ty}^2\,.
     \label{eq:F_vol_free_vector}
\end{equation}
As opposed to the scalar sector result, we now conclude that vector perturbations, at fixed volume, always increase the free energy. Once again, this is due to the fact that the combination in parenthesis is positive for all non-vanishing wave numbers, as found in \cite{Emparan:2017qxd}.

Once volume modifications are accounted for, the quadratic change in the free energy caused by a deformation of the boundary geometry is fixed entirely by the Love numbers, which describe the response of the plasma to the deformation. Equation~\eqref{eq:F_vol_free_scalar} determines that scalar deformations are thermodynamically favored, while Eq.~\eqref{eq:F_vol_free_vector} shows that vector deformations are disfavored.

%%%%%%%%%%%%%%%%%%%%%%%%%%%%%%%%%%%%%%%
%%%%%%%%%%%%%%%%%%%%%%%%%%%%%%%%%%%%%%%
\section{Conclusions and outlook}
\label{sec:conclusions}

We have studied the static gravitational response of the AdS soliton and its consequences for the holographic confinement/deconfinement transition. The map between the soliton and the planar AdS black brane relates their perturbation equations and establishes equality of the corresponding Love numbers at the unperturbed critical temperature, for the plane wave perturbations considered here. Since this map exchanges perturbation channels, the same boundary deformation can nevertheless source different Love numbers in the two phases.
We then used this linear response to determine the quadratic correction to the free energy density, both of the soliton and of the black brane, which allowed us to assess the effect of second-order plane wave perturbations on the confinement/deconfinement phase transition and the critical temperature.
These results provide the Love numbers with a direct thermodynamic meaning.

The comparison between Love numbers of the two spacetimes requires a common definition of sources and responses, inherited from the soliton-brane map \eqref{eq:mapping}. Gauge invariance alone does not fix this definition: different choices of gauge-invariant master variables can lead to different normalizations or assignments of source and response coefficients. 
The equality established here therefore refers to the mapped variables with consistent boundary conventions and renormalization prescriptions. It does not imply equality of the complete stress tensors or of the thermodynamic properties of the two backgrounds.

Since the first-order free energy density correction vanishes for the plane wave sources considered, determining the preferred phase requires including quadratic corrections. 
A direct consequence of the equality between Love numbers of the brane and of the soliton is that, for $n=3$, the difference of the free energy densities, at quadratic order, is independent of the vector sector perturbations, both linear and quadratic. This surprising cancellation is particular to the $n=3$ case, and does not extend to higher dimensions, where components belonging to the vector channel of the black brane and of the soliton enter differently in the resulting quadratic correction to the free energy density.
Nevertheless, the remaining contributions depend on the background stress tensors and on the prescribed boundary geometry, so that equal Love numbers do not generally imply that the phase transition is unaffected. 
For $n\geq4$, the free energy difference, and hence the critical temperature, depends on the wavelength of the deformation through the differences $\lambda_0-\lambda_2$ and $\lambda_2-\lambda_1$. Our expressions hold for $3\leq n\leq7$, and the logarithmic contributions, occurring when $n=4$ and $n=6$, exactly cancel in the free energy difference.

A crucial ingredient of this calculation is the boundary metric \eqref{eq:bdy_metric_pert} expanded up to quadratic order in perturbations.
The quadratic free energy contains both the response to linear perturbations and the coupling of quadratic perturbations to the unperturbed stress tensor. 
These terms must be retained together to obtain a gauge-invariant result. 

The temperature-shift formula derived in this work relies on a nonzero entropy discontinuity, characteristic of a first-order phase transition (see Eq.~\eqref{eq:critical_temperature_shift}), and therefore does not apply directly to second-order phase transitions. 
Holographic examples of continuous transitions to spontaneously modulated phases, and studies of amplitude modes near criticality, provide concrete settings in which to investigate this question~\cite{Donos:2016magnetisation, Donos:2022amplitude}. 

Fixed boundary volume geometric comparisons and holographic spatial deformations provide related settings for studying free energy response~\cite{Fischetti:2018vacua, Cheamsawat:2018geometry, Donos:2014helical}. In particular, our black brane result reproduces exactly the fixed-volume free energy of~\cite{Cheamsawat:2018geometry}, which identifies the quantity computed there with the scalar Love number, while vector deformations, not considered there, increase the free energy at fixed volume. More generally, our results allowed to compare two competing phases on an identically deformed boundary, allowing the geometric response to determine the displacement of the critical temperature characterizing the transition.

The comparison of tidal responses across different gravitational configurations also connects with recent studies of the black hole--string correspondence~\cite{Emparan:2026wlm}. The emphasis here is on the canonical free energy difference between two saddles with common boundary metric. It is this thermodynamic comparison that turns the relation between their Love numbers into an explicit statement about phase selection.

Our work can be naturally extended to the analysis of quadratic perturbations of the Hawking-Page transition between thermal global AdS and the Schwarzschild-AdS black hole. In this case, no exact map relates the two saddles and their Love numbers are generally different~\cite{Franzin:2024cah}.
Another interesting direction is the exploration of similar effects in the context of the phase structure of higher derivative gravity~\cite{Frassino:2014pha}, for instance, studying the transition between charged planar black branes and charged solitons~\cite{Sajadi:2026xpo}. 

Our analysis compares two geometries (AdS soliton and black brane) in the limit of small boundary deformations at fixed wave number $k$. Bulk solutions interpolating between these two geometries have been constructed and holographically correspond to so-called plasma balls: localized, finite-energy lumps of deconfined plasma surrounded by a confining vacuum~\cite{Aharony:2005bm, Emparan:2009dj}. Their stability properties and dynamics have been discussed in~\cite{Cardoso:2009bv, Cardoso:2009nz, Figueras:2014lka, Bantilan:2020pay}. It would be interesting to study the connection between such mechanical stability and our thermodynamic analysis.

Overall, our results show that tidal Love numbers, usually regarded as properties of individual gravitating objects, also enter the competition between holographic phases on inhomogeneously deformed boundaries. Together with the contact terms fixed by the background stress tensors and by the boundary geometry, they provide an analytic control on how a phase transition responds to deformations of the ambient geometry, beyond homogeneous thermodynamics.

\bigskip

\section*{Acknowledgements}
We thank Roberto Emparan for useful discussions and comments. The work of L.C.T. was partly supported by the FI-SDUR predoctoral fellowship (2022 FISDU 00216) from the Department of Research and Universities of the Generalitat de Catalunya. A.M.F. acknowledges the support from EU Horizon 2020 Research and Innovation Programme under the Marie Sk\l{}odowska-Curie Grant Agreement no. 101149470. The work of J.G. received the support of the fellowship LCF/BQ/DI23/11990069 from “la Caixa” Foundation (ID 100010434). J.V.R. acknowledges support from the Center for Astrophysics and Gravitation (CENTRA/IST/ULisboa)
through grants UID/PRR/00099/2025 and UID/00099/2025.

%%%%%%%%%%%%%%%%%%%%%%%%%%%%%%
\bibliographystyle{JHEP}
\bibliography{references_ads_soliton_love}

\newpage

\appendix
%%%%%%%%%%%%%%%%%%%%%%%%%%%%%%%%%%%%%%%%%%%%
\section{Renormalized stress tensor and corrections to the free energy in higher dimensions}\label{app:stress-tensor-free-energy-higher-n}

%%%%%%%%%%%%%%%%%%%%%%%%%%%%%%
\subsection{Free energy for higher \texorpdfstring{$n$}{n}}
\label{app:higher_n}

In this subsection, we extend the results of the quadratic free energy corrections to a general number of boundary dimensions $n$.
	
The first contact terms for the black brane and the soliton are
\begin{align}
    \F_{\mathrm{con},1,b}^{(2)}
    &=-\frac{\mu_bLR^{n-1}}{256\pi G}
    \bigl[3(n-1)\olh_{tt}^2+(n-2)\olh_{tt}\olh_b
    +\olh_b^2-4U_b-4(n-2)V_b\bigr]\,,
    \\
    \F_{\mathrm{con},1,s}^{(2)}
    &=-\frac{\mu_sLR^{n-1}}{256\pi G}
    \bigl[3(n-1)\olh_{yy}^2-(n-2)\olh_{yy}\olh_s
    +\olh_s^2-4U_s+4(n-2)V_s\bigr]\,,
\end{align}
where, for the black brane, we have defined
\begin{equation}
    U_b=\sum_{\ulI\,\ulJ} \olh_{\ulI\,\ulJ}^2\,,\qquad
    V_b=\sum_{\ulI} \olh_{t\ulI}^2\,, \qquad \ulI,\ulJ\in\{y,x_{\ull}\}\,,
\end{equation}
and, for the soliton,
\begin{equation}
    U_s=
    \sum_{\ulA,\ulB} \eta_s^{\ulA\,\ulC}\eta_s^{\ulB\,\ulD} \olh_{\ulA\,\ulB}\olh_{\ulC\,\ulD}\,, 
    \qquad
    V_s=
    \eta_s^{\ulA\,\ulB} \olh_{y\ulA}\olh_{y\ulB}\,, 
    \qquad 
    \ulA,\ulB\in\{t,x_{\ull}\}\,,
\end{equation}
with $\eta_s=\operatorname{diag}(-1,1,\ldots,1)$.

The second contact term is
\begin{align}
    \F_{\mathrm{con},2,b}^{(2)}
    &=-\frac{\mu_bLR^{n-1}}{32\pi G}\,Q_b\,,
    \\
    \F_{\mathrm{con},2,s}^{(2)}
    &=-\frac{\mu_sLR^{n-1}}{32\pi G}\,Q_s\,,
\end{align}
where

\vspace{-0.8cm}

\begin{align}
    Q_b&=(n-1)\olq_{tt}+\olq_{yy}+\olq_{zz}
    +\sum_{\ull=1}^{n-3}\olq_{\ull\,\ull}\,,
    \\
    Q_s&=-\olq_{tt}-(n-1)\olq_{yy}+\olq_{zz}
    +\sum_{\ull=1}^{n-3}\olq_{\ull\,\ull}\,.
\end{align}

\vspace{-0.3cm}

The non-contact contributions are
\begin{align}
    \mathcal F_{\mathrm{non-con},b}^{(2)}
    =-\frac{LR^{n-1}}{256\pi G}\biggl\{
    &\frac{\mu_b}{n-1}\left[
    (n-2)\olh_{tt}^2-n(n-3)\olh_{tt}\olh_b-n\olh_b^2
    \notag+2(n-1)U_b-4(n-1)V_b\right]
    \notag\\
    &+\frac{2n(n-2)\lambda_0^b}{(n-1)R^n}\olH_b^2
    +\frac{2n\lambda_2^b}{R^n}
    \left(U_b-\frac{\olh_b^2}{n-2}\right)
    \notag\\
    &-\frac{4n\lambda_1^b}{R^n}V_b+\mathcal L_n[\olh]
    \biggr\},\\
    \mathcal F_{\mathrm{non-con},s}^{(2)}
    =-\frac{LR^{n-1}}{256\pi G}\biggl\{
    &\frac{\mu_s}{n-1}\left[
    (n-2)\olh_{yy}^2+n(n-3)\olh_{yy}\olh_s-n\olh_s^2+2(n-1)U_s+4(n-1)V_s\right]
    \notag\\
    &+\frac{2n(n-2)\lambda_0^s}{(n-1)R^n}\olH_s^2
    +\frac{2n\lambda_2^s}{R^n}
    \left(U_s-\frac{\olh_s^2}{n-2}\right)
    \notag\\
    &+\frac{4n\lambda_1^s}{R^n}V_s+\mathcal L_n[\olh]
    \biggr\}.
\end{align}
The tensor contributions are absent for $n=3$. The local term $\mathcal L_n[\olh]$ arises from the logarithmic terms in the near-boundary expansions and the holographic renormalization prescription and is only present at even $n$. For $n=4$,
\begin{align}
    \mathcal L_{4,b}[\olh]
    &=-\frac{k^4}{4}\left\{
    \olH_b^2+\frac{3}{2}
    \left[\frac{1}{2}(\olh_{xx}-\olh_{yy})^2
    +2\olh_{xy}^2\right]-3V_b
    \right\}
    \notag\\
    \mathcal L_{4,s}[\olh]&=-\frac{k^4}{4}\left\{
    \olH_s^2+\frac{3}{2}
    \left[\frac{1}{2}(\olh_{tt}+\olh_{xx})^2
    -2\olh_{tx}^2\right]+3V_s
    \right\}.
\end{align}
For the same boundary sources and the same renormalization prescription, these expressions satisfy
$\mathcal L_{4,b}[\olh]=\mathcal L_{4,s}[\olh]
\equiv\mathcal L_4[\olh]$.

Summing the three contributions gives
\begin{align}
    \mathcal F_b^{(2)}
    =-\frac{LR^{n-1}}{256\pi G}\biggl\{
    &\mu_b\left[
    \frac{(3n^2-5n+1)\olh_{tt}^2
    +2\olh_{tt}\olh_b-\olh_b^2}{n-1}-2U_b-4(n-1)V_b+8Q_b\right]
    \notag\\
    &+\frac{2n(n-2)\lambda_0^b}{(n-1)R^n}\olH_b^2
    +\frac{2n\lambda_2^b}{R^n}
    \left(U_b-\frac{\olh_b^2}{n-2}\right)
    \notag\\
    &-\frac{4n\lambda_1^b}{R^n}V_b+\mathcal L_n[\olh]
    \biggr\},\\
    \mathcal F_s^{(2)}
    =-\frac{LR^{n-1}}{256\pi G}\biggl\{
    &\mu_s\left[
    \frac{(3n^2-5n+1)\olh_{yy}^2
    -2\olh_{yy}\olh_s-\olh_s^2}{n-1}-2U_s+4(n-1)V_s+8Q_s\right]
    \notag\\
    &+\frac{2n(n-2)\lambda_0^s}{(n-1)R^n}\olH_s^2
    +\frac{2n\lambda_2^s}{R^n}
    \left(U_s-\frac{\olh_s^2}{n-2}\right)
    \notag\\
    &+\frac{4n\lambda_1^s}{R^n}V_s+\mathcal L_n[\olh]
    \biggr\}\,.
\end{align}

%%%%%%%%%%%%%%%%%%%%%%%%%%%%%%

%%%%%%%%%%%%%%%%%%%%%%%%%%%%%
\subsection{Stress tensor and free energy corrections for \texorpdfstring{$n=4$}{n=4}}

The expectation value of the renormalized stress tensor for the AdS$_5$ black brane is~\cite{Emparan:2017qxd}
\begin{align}
    \frac{8\pi G}{{R^3}}\, 
    \langle T_{\ulalpha\,\ulbeta}
    \rangle_b\,
    dx^{\ulalpha}dx^{\ulbeta}
  &=
    \frac{\mu_b}{2}
    \bigl(3dt^2+dz^2+dy^2+dx^2\bigr)
\notag\\
  &\quad
    +\left[
    2\olh_\times^b\,dy\,dx
    +\olh_+^b(dy^2-dx^2)
    \right]e^{ikz}
    \!\left(
    \tfrac{2\lambda^{\,b}_2}{R^{4}}
    +\tfrac{\mu_{b}}{2}
    -\tfrac{3k^{4}}{32}
    \right)
\notag\\
  &\quad
    +2\bigl(\olh_{tx}\,dt\,dx + \olh_{ty}\,dt\,dy\bigr)e^{ikz}
    \!\left(
    \tfrac{2\lambda^{\,b}_1}{R^{4}}
    +\tfrac{\mu_{b}}{2}
    -\tfrac{3k^{4}}{32}
    \right)
\notag\\
  &\quad
    +\frac{\mu_b}{2}\,
    \olh_{tt} e^{ikz}
    \bigl(3dt^2+dz^2+dy^2+dx^2\bigr)
\notag\\
  &\quad
    +\olH_b\,dt^2 e^{ikz}
    \left[
    \tfrac{4}{3}\!
    \left(
    \tfrac{\lambda^{\,b}_0}{R^{4}}-\mu_{b}
    \right)
    -\tfrac{k^{4}}{16}
    \right]
\notag\\
  &\quad
    +\olH_b(dy^2+dx^2)e^{ikz}\!
    \left(
    \tfrac{2\lambda^{\,b}_0}{3R^{4}}
    -\tfrac{\mu_{b}}{6}
    -\tfrac{k^{4}}{32}
    \right)
\notag\\
  &\quad
    +\frac{\mu_b}{2}\,\olh_{tt}\,
    dz^2 e^{ikz}\,,
\label{eq:app-stress-tensor-AdS5-black-brane}
\end{align}
where 
$\olh_{+}^b=\olh_{yy}^T=-\olh_{xx}^T=\frac{1}{2}(\olh_{yy}-\olh_{xx})$ 
and 
$\olh_\times^b =\olh_{xy}=\olh_{yx}$ are the two polarizations of the tensor sector, 
$\olH_b=(\olh_{xx}+\olh_{yy})/2+\olh_{tt}$, and $\mu_{b}=v_{h}^{-4}$.

Similarly, the stress tensor for the AdS$_5$ soliton reads
\begin{align}
    \frac{8\pi G}{{R^3}}\, 
    \langle T_{\ulalpha\,\ulbeta} \rangle_s\,
    dx^{\ulalpha}dx^{\ulbeta}
  &= 
    \frac{\mu_{s}}{2}
    \bigl(
    -dt^{2}+dz^{2}-3dy^{2}+dx^{2}
    \bigr)
\nonumber\\
  &\quad
    + \left[2\olh_{\times}^s dt\,dx 
    + \olh_{+}^s(-dt^{2}-dx^{2})\right] e^{ikz}\!
    \left(
    \tfrac{2\lambda^{\,s}_2}{R^{4}}
    +\tfrac{\mu_{s}}{2}
    -\tfrac{3k^{4}}{32}
    \right)
\nonumber\\
  &\quad
    + 2\bigl(\olh_{yx} dy\,dx + \olh_{ty} dt\,dy\bigr) e^{ikz}\!
    \left(
    \tfrac{2\lambda^{\,s}_1}{R^{4}}
    +\tfrac{\mu_{s}}{2}
    -\tfrac{3k^{4}}{32}
    \right)
\nonumber\\
  &\quad
    + \frac{\mu_{s}}{2}\,\olh_{yy}\, e^{ikz}
    \bigl(dt^{2}-dz^{2}+3dy^{2}-dx^{2}\bigr)
   \nonumber\\
  &\quad
    - \olH_s\, dy^{2} e^{ikz}\!
    \left[\tfrac{4}{3}\!
    \left(
    \tfrac{\lambda^{\,s}_0}{R^{4}}-\mu_{s}
    \right)
    -\tfrac{k^{4}}{16}\right]
\nonumber\\
  &\quad
    + \olH_s\,(-dt^{2}+dx^{2}) e^{ikz}\!
    \left(
    \tfrac{2\lambda^{\,s}_0}{3R^{4}}
    -\tfrac{\mu_{s}}{6}
    -\tfrac{k^{4}}{32}
    \right)
\nonumber\\
  &\quad
    - \frac{\mu_{s}}{2}\,\olh_{yy}\, dz^{2} e^{ikz}\,,
  \label{eq:T-sol5}
\end{align}
where $\olh_{+}^s=-\olh_{tt}^T=-\olh_{xx}^T=-\frac{1}{2}(\olh_{tt}+\olh_{xx})$ 
and 
$\olh_\times^s =\olh_{tx}=\olh_{xt}$ are the two polarizations of the tensor sector, 
$\olH_s=(\olh_{xx}-\olh_{tt})/2-\olh_{yy}$, 
and 
$\mu_{s}=v_{0}^{-4}$ 
in this case.
The first line on the right-hand side of Eq.~\eqref{eq:T-sol5} corresponds to the background renormalized stress tensor, $\langle T_{\alpha\beta}^{(0)}\rangle_s$.
The second line gives the tensor response (carrying the tensor Love number), while the third line describes the vector response (carrying the vector Love number). The remaining lines yield the scalar response.

Similarly to the $n=3$ case, the AdS$_5$ soliton stress tensor is
obtained from the AdS$_5$ black brane stress tensor upon the double analytic continuation $t\leftrightarrow iy$, which maps the two expressions through~\eqref{eq:mapping_perts} and~\eqref{eq:mapping-dx}.

For the second-order correction to the free energy of the AdS$_5$ black brane we find
\begin{align}
    \mathcal F_b^{(2)}(\olh,\olq;\mu_b)
    =-\frac{LR^3}{768\pi G}
    \Bigg\{
  & \mu_b(B_b+24Q_b)+ 
    \frac{16\lambda_0^b}{R^4}\olH_b^{\,2}
    +\frac{12\lambda_2^b}{R^4}
    \left[(\olh_{xx}-\olh_{yy})^2
    +4\olh_{xy}^{\,2}\right]
\nonumber\\
  & -\frac{48\lambda_1^b}{R^4}
    (\olh_{tx}^{\,2}+\olh_{ty}^{\,2})
    -\frac{3k^4}{4}K_b\Bigg\}\,,
\label{eq:n4-Fb}
\end{align}
where 
\begin{eqnarray}
  B_b &=&
  29\olh_{tt}^{\,2}
  +2\olh_{tt}(\olh_{xx}+\olh_{yy})
  -7(\olh_{xx}^{\,2}+\olh_{yy}^{\,2})
  -2\olh_{xx}\olh_{yy}
  -36(\olh_{tx}^{\,2}
  +\olh_{ty}^{\,2})
  -12\olh_{xy}^{\,2}\,,\quad
\label{eq:n4-Bb}
\\
  Q_b &=&
  3\olq_{tt}+\olq_{zz}+\olq_{xx}
  +\olq_{yy}\,,
\label{eq:n4-Qb}
\\
  \olH_b &=&
  \olh_{tt}
  +\frac{1}{2} \left(\olh_{xx} +\olh_{yy} \right)\,,
\end{eqnarray}
and the contributions from the conformal anomaly are
\begin{flalign}
  &K_b=
  \olH_b^{\,2}
  +\frac34(\olh_{xx}-\olh_{yy})^2
  +3(\olh_{xy}^{\,2}-\olh_{tx}^{\,2}-\olh_{ty}^{\,2})\,.
\label{eq:n4-Kc}
\end{flalign}

Similarly, the second-order correction to the free energy of the AdS$_5$ soliton is
\begin{align}
  \mathcal F_s^{(2)}(\olh,\olq;\mu_s)
  =-\frac{LR^3}{768\pi G}\Bigg\{&\mu_s(B_s+24Q_s)+\frac{16\lambda_0^s}{R^4}\olH_s^{\,2}+\frac{12\lambda_2^s}{R^4}
  \left[(\olh_{tt}+\olh_{xx})^2
  -4\olh_{tx}^{\,2}\right]
\nonumber\\
  &+\frac{48\lambda_1^s}{R^4}
   (\olh_{xy}^{\,2}-\olh_{ty}^{\,2})
   -\frac{3k^4}{4}K_s\Bigg\},
\label{eq:n4-Fs}
\end{align}
where
\begin{eqnarray}
  B_s &=&
  -7\olh_{tt}^{\,2}
  +2\olh_{tt}(\olh_{xx}+\olh_{yy})
  -7\olh_{xx}^{\,2}
  +29\olh_{yy}^{\,2}
  -2\olh_{xx}\olh_{yy}
  +12\olh_{tx}^{\,2}
  -36\olh_{ty}^{\,2}
  +36\olh_{xy}^{\,2}\,,\qquad
\label{eq:n4-Bs}
\\
  Q_s &=&
  -\olq_{tt}+\olq_{zz}
  +\olq_{xx}-3\olq_{yy}\,,
\label{eq:n4-Qs}
\\
  \olH_s &=&
  -\olh_{yy}
  +\frac{1}{2}
  \left(\olh_{xx}-\olh_{tt}\right)\,,
\end{eqnarray}
and
\begin{equation}
  K_s=\olH_s^{\,2}
  +\frac34(\olh_{tt}+\olh_{xx})^2
  -3(\olh_{tx}^{\,2}
  -\olh_{xy}^{\,2}
  +\olh_{ty}^{\,2})\,.
\label{eq:n4-Kc-soliton}
\end{equation}
Note that~\eqref{eq:n4-Kc-soliton} is the same as~\eqref{eq:n4-Kc} upon the double analytic continuation \eqref{eq:mapping_perts}. In fact, $K_s=K_b$ even without performing the double Wick rotation! This remarkable identity implies that these two contributions cancel when computing the difference $\Delta \F^{(2)}$.

At the unperturbed critical point, where $\beta=L$ and $\mu_b=\mu_s\equiv\mu=\left(\frac{\pi}{L}\right)^4$, the Love numbers of the two phases match, so we define $\lambda_i^b=\lambda_i^s\equiv\lambda_i$ for $i=0,1,2$. 
Computing the free energy difference and evaluating at the unperturbed critical point, we find
\begin{align}
  \Delta\mathcal F^{(2)}&
  =\mathcal F_b^{(2)}(\olh,\olq;\mu_b=\mu)
  -\mathcal F_s^{(2)}(\olh,\olq;\mu_s=\mu)
\nonumber
\\
  &=-\frac{LR^3}{64\pi G}\Bigg\{\mu \D_4
   +\frac{\lambda_0-\lambda_2}{R^4}
   \mathcal{Y}_4
   +\frac{4(\lambda_2-\lambda_1)}{R^4}
   \mathcal{X}_4
   \Bigg\}\,,
\label{eq:n4-DeltaF}
\end{align}
where
\begin{align}
  \D_4&=
  3(\olh_{tt}^{\,2}-\olh_{yy}^{\,2})
  -4\mathcal{X}_4
  +8(\overline q_{tt}+\overline q_{yy})\,.
\label{eq:n4-D4}
\\
\mathcal{X}_4
&=\olh_{tx}^{\,2}
+\olh_{xy}^{\,2}\,,
\label{eq:n4-X4}
\\
\mathcal{Y}_4
&=\left(\olh_{tt}+\olh_{yy}\right)
\left(\olh_{tt}-\olh_{yy}
+2\olh_{xx}\right)\,.
\label{eq:n4-Y4}
\end{align}
%

%%%%%%%%%%%%%%%%%%%%%%%%%%%%%%%%%
%%%%%%%%%%%%%%%%%%%%%%%%%%%%%%%%%
\subsection{Stress tensor and free energy corrections for \texorpdfstring{$n=5$}{n=5}}

For $n=5$, there are two spatial boundary coordinates that are orthogonal to both $y$ and $z$. For simplicity we shall denote them as $x_{\ull}=\{x,w\}$ in this section. 
The expectation value of the renormalized stress tensor for the AdS$_6$ black brane reads
\begin{align}
    \frac{8\pi G}{R^4}\,
    \langle T_{\ulalpha\,\ulbeta}\rangle_b\,
    dx^{\ulalpha}dx^{\ulbeta}
  &=
    \frac{\mu_b}{2}\bigl(
    4dt^2+dz^2+dy^2+dx^2+dw^2
    \bigr)
\notag\\
  &\quad
    +2\bigl(
    \olh_{yx}\,dy\,dx
    +\olh_{yw}\,dy\,dw
    +\olh_{xw}\,dx\,dw
    \bigr)e^{ikz}
    \!\left(
    \tfrac{5\lambda^{\,b}_2}{2R^5}
    +\tfrac{\mu_b}{2}
    \right)
\notag\\
  &\quad
    +\left[
    \olh_{+,1}\bigl(dy^2-\tfrac{1}{2}(dx^2+dw^2)\bigr)
    +\olh_{+,2}\bigl(dx^2-dw^2\bigr)
    \right]e^{ikz}
    \!\left(
    \tfrac{5\lambda^{\,b}_2}{2R^5}
    +\tfrac{\mu_b}{2}
    \right)
\notag\\
  &\quad
    +2\bigl(
    \olh_{ty}\,dt\,dy
    +\olh_{tx}\,dt\,dx
    +\olh_{tw}\,dt\,dw
    \bigr)e^{ikz}
    \!\left(
    \tfrac{5\lambda^{\,b}_1}{2R^5}
    +\tfrac{\mu_b}{2}
    \right)
\notag\\
  &\quad
    +\frac{3\mu_b}{4}\,\olh_{tt}\,e^{ikz}
    \bigl(
    4dt^2+dz^2+dy^2+dx^2+dw^2
    \bigr)
\notag\\
  &\quad
    +\olH_b\,dt^2 e^{ikz}\,\frac{15}{8}
    \!\left(
    \tfrac{\lambda^{\,b}_0}{R^5}
    -\tfrac{3\mu_b}{2}
    \right)
\notag\\
  &\quad
    +\olH_b(dy^2+dx^2+dw^2)e^{ikz}
    \!\left(
    \tfrac{5\lambda^{\,b}_0}{8R^5}
    -\tfrac{7\mu_b}{16}
    \right)
\notag\\
  &\quad
    +\frac{\mu_b}{2}\,\olh_{tt}\,
    dz^2 e^{ikz}\,,
\label{eq:boundary-stress-tensor-6d-brane}
\end{align}
In this case, the tensor sector has five independent polarizations: the three off-diagonal, ``cross'' polarizations, $\olh_{yx}=\olh_{xy}$, $\olh_{yw}=\olh_{wy}$ and $\olh_{xw}=\olh_{wx}$, and the two diagonal, ``plus'' polarizations,
$\olh_{+,1}=\olh_{yy}^T=-2\olh_{xx}^T=-2\olh_{ww}^T$ and $\olh_{+,2}=\frac{1}{2}\left(\olh_{xx}^T-\olh_{ww}^T\right)$. 
These five polarizations describe a transverse traceless symmetric tensor. In the scalar sector, the gauge-invariant combination is $\olH_b=\olh_{tt}+\olh_b/3$, with the trace $\olh_b= \olh_{yy}+\olh_{xx}+\olh_{ww}$. Recall that $\mu_b=v_h^{-5}$ in this case.

Similarly, the renormalized stress tensor for the AdS$_6$ soliton is given by
\begin{align}
    \frac{8\pi G}{R^4}\,
    \langle T_{\ulalpha\,\ulbeta}\rangle_s\,
    dx^{\ulalpha}dx^{\ulbeta}
  &=
    \frac{\mu_s}{2}\bigl(
    -dt^2+dz^2-4dy^2+dx^2+dw^2
    \bigr)
\nonumber\\
  &\quad
    +2\bigl(
    \olh_{tx}\,dt\,dx
    +\olh_{tw}\,dt\,dw
    +\olh_{xw}\,dx\,dw
    \bigr)e^{ikz}
    \!\left(
    \tfrac{5\lambda^{\,s}_2}{2R^5}
    +\tfrac{\mu_s}{2}
    \right)
\nonumber\\
  &\quad
    +\left[
    -\olh_{+,1}\bigl(dt^2+\tfrac{1}{2}(dx^2+dw^2)\bigr)
    +\olh_{+,2}(dx^2-dw^2)
    \right]e^{ikz}
    \!\left(
    \tfrac{5\lambda^{\,s}_2}{2R^5}
    +\tfrac{\mu_s}{2}
    \right)
\nonumber\\
  &\quad
    +2\bigl(
    \olh_{ty}\,dt\,dy
    +\olh_{yx}\,dy\,dx
    +\olh_{yw}\,dy\,dw
    \bigr)e^{ikz}
    \!\left(
    \tfrac{5\lambda^{\,s}_1}{2R^5}
    +\tfrac{\mu_s}{2}
    \right)
\nonumber\\
  &\quad
    +\frac{3\mu_s}{4}\,\olh_{yy}\,e^{ikz}
    \bigl(
    dt^2-dz^2+4dy^2-dx^2-dw^2
    \bigr)
\nonumber\\
  &\quad
    -\olH_s\,dy^2 e^{ikz}\,\frac{15}{8}
    \!\left(
    \tfrac{\lambda^{\,s}_0}{R^5}
    -\tfrac{3\mu_s}{2}
    \right)
\nonumber\\
  &\quad
    +\olH_s(-dt^2+dx^2+dw^2)e^{ikz}
    \!\left(
    \tfrac{5\lambda^{\,s}_0}{8R^5}
    -\tfrac{7\mu_s}{16}
    \right)
\nonumber\\
  &\quad
    -\frac{\mu_s}{2}\,\olh_{yy}\,
    dz^2 e^{ikz}\,.
\label{eq:app-boundary-stress-AdS6-soliton}
\end{align}
For this background, the tensor sector is composed of the three off-diagonal, ``cross'' polarizations $\olh_{tx}=\olh_{xt}$, $\olh_{tw}=\olh_{wt}$ and $\olh_{xw}=\olh_{wx}$, and the two diagonal, ``plus'' polarizations, $\olh_{+,1}=-\olh_{tt}^T=-2\olh_{xx}^T=-2\olh_{ww}^T$ and $\olh_{+,2}=\frac{1}{2}\left(\olh_{xx}^T-\olh_{ww}^T\right)$, while in the scalar sector we have $\olH_s=-\olh_{yy}+\olh_s/3$, with $\olh_s=-\olh_{tt}+\olh_{xx}+\olh_{ww}$. In this case, $\mu_s=v_0^{-5}$.

As in the lower-dimensional cases, the boundary stress tensors of the black brane and the soliton are related through the double analytic continuation~\eqref{eq:mapping_perts} and~\eqref{eq:mapping-dx}.

For the second-order correction to the free energy of the AdS$_6$ black brane we find 
\begin{align}
    \F_b^{(2)}(\olh,\olq;\mu_b)
  &=
    -\frac{LR^4}{1024\pi G}\Biggl\{
    \mu_b(B_b+32Q_b)
    +\frac{30\lambda_0^b}{R^5}\olH_b^{\,2}
    -\frac{80\lambda_1^b}{R^5}
    \left(\olh_{tx}^{\,2}
    +\olh_{ty}^{\,2}
    +\olh_{tw}^{\,2}\right)
\label{eq:n5-Fb}
\\
  &\!\!\!\!\!\!\!\!
    +\frac{80\lambda_2^b}{3R^5}\Bigl[
    \olh_{xx}^{\,2} 
    +\olh_{yy}^{\,2}
    +\olh_{ww}^{\,2}
    -\olh_{xx}\olh_{yy}
    -\olh_{xx}\olh_{ww}-\olh_{yy}\olh_{ww}
    +3\left(\olh_{xy}^{\,2}
    +\olh_{xw}^{\,2}
    +\olh_{yw}^{\,2}\right)
    \Bigr]
    \Biggr\}\,,
\nonumber
\end{align}
where 
$\olH_b=\olh_{tt}
+\frac{1}{3} \left(\olh_{xx}+\olh_{yy}+\olh_{ww}\right)$ 
and
\begin{align}
B_b={}&
    51\olh_{tt}^{\,2}
    +2\olh_{tt}\left(\olh_{xx}
    +\olh_{yy}+\olh_{ww}\right)
    -9\left(\olh_{xx}^{\,2}
    +\olh_{yy}^{\,2}
    +\olh_{ww}^{\,2}\right)
\nonumber\\
  &-2\left(\olh_{xx}\olh_{yy}
    +\olh_{xx}\olh_{ww} +\olh_{yy}\olh_{ww}\right)
    -64\left(\olh_{tx}^{\,2}    +\olh_{ty}^{\,2}    +\olh_{tw}^{\,2}\right)
\nonumber\\
  &-16\left(\olh_{xy}^{\,2}
    +\olh_{xw}^{\,2}
    +\olh_{yw}^{\,2}\right)\,,
\label{eq:n5-Bb}
\\
Q_b={}
    &4\olq_{tt}+\olq_{xx}
    +\olq_{yy}
+\olq_{zz}+\olq_{ww}\,.
\label{eq:n5-Qb}
\end{align}

Similarly, the correction to the free energy of the AdS$_6$ soliton is
\begin{align}
\F_s^{(2)}(\olh,\olq;\mu_s)
  &=
    -\frac{LR^4}{1024\pi G}\Biggl\{
    \mu_s(B_s+32Q_s)
    +\frac{30\lambda_0^s}{R^5}\olH_s^{\,2}
    +\frac{80\lambda_1^s}{R^5}
    \left(\olh_{xy}^{\,2}
    +\olh_{yw}^{\,2}
    -\olh_{ty}^{\,2}\right)
\label{eq:n5-Fs}
\\
  &\!\!\!\!\!\!\!\!
    +\frac{80\lambda_2^s}{3R^5}\Bigl[
    \olh_{tt}^{\,2}
    +\olh_{xx}^{\,2}
    +\olh_{ww}^{\,2}
    +\olh_{tt}\left(\olh_{xx}+
    \olh_{ww}\right)
    -\olh_{xx}\olh_{ww}
    +3\left(\olh_{xw}^{\,2}-\olh_{tx}^{\,2}-\olh_{tw}^{\,2}\right)
    \Bigr]
    \Biggr\}\,,
\nonumber
\end{align}
where 
$\olH_s= -\olh_{yy}
+\frac{1}{3}\left(-\olh_{tt}+\olh_{xx}
+\olh_{ww}\right)$ together with $\mu_s=v_0^{-5}$ 
and  
\begin{align}
  B_s={}
  &
    51\olh_{yy}^{\,2}
    -9\left(\olh_{tt}^{\,2}
    +\olh_{xx}^{\,2}
    +\olh_{ww}^{\,2}\right)
    +2\olh_{tt}\left(\olh_{xx}
    +\olh_{yy}
    +\olh_{ww}\right)
\nonumber\\
  &
    -2\left(\olh_{xx}\olh_{yy}
    +\olh_{xx}\olh_{ww}
    +\olh_{yy}\olh_{ww}\right)
    +16\left(\olh_{tx}^{\,2}
    +\olh_{tw}^{\,2}\right)
    -64\olh_{ty}^{\,2}
\nonumber\\
  &
    +64\left(\olh_{xy}^{\,2}  +\olh_{yw}^{\,2}\right)
    -16\olh_{xw}^{\,2}\,,
\label{eq:n5-Bs}
\\
  Q_s={}
  &
  -\olq_{tt}
  +\olq_{xx}
  -4\olq_{yy}
  +\olq_{zz}
  +\olq_{ww}\,.
\label{eq:n5-Qs}
\end{align}

At the unperturbed critical point, where $\beta=L$ and
$\mu_b=\mu_s\equiv\mu=\left(\frac{4\pi}{5L}\right)^5$, the corresponding Love numbers agree between phases, such that $\lambda_i^b=\lambda_i^s\equiv\lambda_i$ for $i=0,1,2$. Computing the free energy difference and evaluating it at the unperturbed critical point, we find
\begin{align}
\Delta\F^{(2)}
  &=\F_b^{(2)}(\olh,\olq;\mu_b=\mu)
    -\F_s^{(2)}(\olh,\olq;\mu_s=\mu)
\nonumber\\
  &=-\frac{5LR^4}{256\pi G}\Biggl\{
    \mu \D_5
    +\frac{2(\lambda_0-\lambda_2)}{3R^5}\mathcal{Y}_5
+\frac{4(\lambda_2-\lambda_1)}{R^5}\mathcal{X}_5
\Biggr\}\,,
\label{eq:n5-DeltaF}
\end{align}
where we have defined the source combinations
\begin{align}
\D_5
&=3\left(\olh_{tt}^{\,2}-\olh_{yy}^{\,2}\right)
-4\mathcal{X}_5
+8\left(\bar{q}_{tt}+\bar{q}_{yy}\right)\,,
\label{eq:n5-D5}
\\
\mathcal{X}_5
&=\olh_{tx}^{\,2}+\olh_{tw}^{\,2}
+\olh_{xy}^{\,2}+\olh_{yw}^{\,2}\,,
\label{eq:n5-X5}
\\
\mathcal{Y}_5
&=2\left(\olh_{tt}+\olh_{yy}\right)
\left(\olh_{tt}-\olh_{yy}
+\olh_{xx}+\olh_{ww}\right)\,.
\label{eq:n5-Y5}
\end{align}

\bigskip

%%%%%%%%%%%%%%%%%%%%%%%%%%%%%%%%%%%%%%%%%%
\section{Ward identities and gauge invariance of the second-order free energy}
\label{app:ward-identities-second-order}
%%%%%%%%%%%%%%%%%%%%%%%%%%%%%%%%%%%%%%%%%%

In this appendix we clarify the role played by the second-order boundary metric perturbation $q_{\ulalpha\,\ulbeta}$ in the free-energy expansion. The main result is
that the Ward identities do not determine $q_{\ulalpha\,\ulbeta}$ uniquely. Instead, they
determine how $q_{\ulalpha\,\ulbeta}$ must transform together with the first-order source
$h_{\ulalpha\,\ulbeta}$ under a finite residual gauge transformation. Taking this
transformation into account, we then confirm that the complete second-order free energy is
gauge invariant.

%%%%%%%%%%%%%%%%%%%%%%%%%%%%%%%%%%
\subsection{Diffeomorphism and Weyl Ward identities}

Our starting point is the relation $ I_{\mathrm{E,ren}}[\gamma] = \beta F[\gamma]$ between the renormalized generating functional of the boundary theory and the free energy, and the connection of its variation with the stress tensor,
\begin{equation}
    \delta I_{\mathrm{E,ren}}
    =
    -\frac{1}{2}
    \int d^n x\,\sqrt{-\gamma}\,
    \langle T^{\ulalpha\,\ulbeta}\rangle\,
    \delta \gamma_{\ulalpha\,\ulbeta}\,.
\label{eq:app-first-variation-W}
\end{equation}
Since we study metric perturbations that are periodic in $z$, with wave number $k$, for simplicity we consider now the free energy in a unit cell of length $2\pi/k$ in the $z$-direction.

Under an infinitesimal boundary diffeomorphism generated by $\xi^{\ulalpha}$, together with a Weyl transformation of parameter $\sigma$, the metric varies as
\begin{equation}
    \delta_{\xi,\sigma} \gamma_{\ulalpha\,\ulbeta}
    =
    \mathcal{L}_{\xi} \gamma_{\ulalpha\,\ulbeta}
    +
    2\sigma\gamma_{\ulalpha\,\ulbeta}
    =
    2\nabla_{(\ulalpha}\xi_{\ulbeta)}
    +
    2\sigma\gamma_{\ulalpha\,\ulbeta}\,,
\label{eq:app-combined-transformation}
\end{equation}
where $\mathcal{L}$ denotes the Lie derivative.
The diffeomorphism and Weyl parameters are kept distinct, since a generic Weyl transformation cannot be represented as a boundary diffeomorphism. 
In the residual transformation considered below, $\xi^{\ulalpha}$ and $\sigma$ are related by the requirement that the boundary gauge condition be preserved, but both pieces of the transformation remain necessary.

Substitution into Eq.~\eqref{eq:app-first-variation-W}, followed by an integration by parts, gives
\begin{equation}
    \delta_{\xi,\sigma} I_{\mathrm{E,ren}}
    =
    \int d^n x\,\sqrt{-\gamma}\,
    \xi_{\ulbeta}\nabla_{\ulalpha}\langle T^{\ulalpha\,\ulbeta}\rangle
    -
    \int d^n x\,\sqrt{-\gamma}\,
    \sigma\langle T^{\ulalpha}{}_{\ulalpha}\rangle\,,
\label{eq:app-Ward-variation}
\end{equation}
up to a boundary term, which vanishes for the periodic boundary conditions considered.

Invariance of the generating functional for arbitrary $\xi^{\ulalpha}$ and $\sigma$ therefore implies
\begin{align}
    \nabla_{\ulalpha}\langle T^{\ulalpha\,\ulbeta}\rangle
    &=0\,,
\label{eq:app-conservation-Ward}
    \\
    \langle T^{\ulalpha}{}_{\ulalpha}\rangle
    &=0\,.
\label{eq:app-trace-Ward}
\end{align}
The second identity may contain a conformal anomaly in even boundary dimensions, but no such local anomaly is present when the boundary is odd-dimensional.

These identities constrain the response of the stress tensor to changes of the boundary metric. They do not, however, determine the second-order metric perturbation independently; rather, they ensure that the complete free energy variation transforms consistently under the residual gauge symmetry.

Recall Eq.~\eqref{eq:sum_tot_F}, in which the quadratic correction to the free energy is decomposed as
\begin{equation}
    F^{(2)}[h,q]
    =
    F^{(2)}_{\mathrm{con,1}}[h]
    +
    F^{(2)}_{\mathrm{con,2}}[q]
    +
    F^{(2)}_{\mathrm{non-con}}[h]\,,
\label{eq:app-F2-split}
\end{equation}
where two terms are quadratic functionals of $h_{\ulalpha\,\ulbeta}$ and one is linear in $q_{\ulalpha\,\ulbeta}$. The three contributions are independent, since the first-order source $h_{\ulalpha\,\ulbeta}$ does not uniquely determine $q_{\ulalpha\,\ulbeta}$.
Indeed, two families of metrics parametrized by $\epsilon$ may share the same linear perturbations (see Eq.~\eqref{eq:bdy_metric_pert}),
\begin{equation}
    \gamma^{(i)}_{\ulalpha\,\ulbeta}(\epsilon)
    =
    \eta_{\ulalpha\,\ulbeta}
    +
    \epsilon\, h_{\ulalpha\,\ulbeta}
    +
    \epsilon^2 q^{(i)}_{\ulalpha\,\ulbeta}
    +
    \order{\epsilon^3}\,,
    \qquad i=1,2\,,
\end{equation}
while differing at second order if $q^{(1)}_{\ulalpha\,\ulbeta} \neq q^{(2)}_{\ulalpha\,\ulbeta}$. 
Thus, the Ward identities cannot determine $q_{\ulalpha\,\ulbeta}$ from $h_{\ulalpha\,\ulbeta}$ alone: 
$q_{\ulalpha\,\ulbeta}$ specifies the second-order continuation of the chosen path in the space of boundary metrics.

The transformation law of the quadratic perturbation follows by transforming the complete metric family, as is also the case for the linear perturbations.
Consider
\begin{equation}
    \gamma'(\epsilon)
    =
    e^{2\epsilon\sigma}\,
    \phi_\epsilon^*\gamma(\epsilon)\,,
\label{eq:app-finite-transformation}
\end{equation}
where $\phi_\epsilon$ is generated by $\xi^{\ulalpha}$ and $\phi_\epsilon^*$ represents its pullback. Using
\begin{equation}
    \phi_\epsilon^*
    =
    1+\epsilon\mathcal{L}_{\xi}
    +\frac{\epsilon^2}{2}\mathcal{L}_{\xi}^{\,2}
    +\order{\epsilon^3}\,,
    \qquad
    e^{2\epsilon\sigma}
    =
    1+2\epsilon\sigma
    +2\epsilon^2\sigma^2
    +\order{\epsilon^3}\,,
\end{equation}
one finds
\begin{align}
    h'_{\ulalpha\,\ulbeta}
    =&
    h_{\ulalpha\,\ulbeta}
    +
    \mathcal{L}_{\xi}\eta_{\ulalpha\,\ulbeta}
    +
    2\sigma\eta_{\ulalpha\,\ulbeta}\,,
\label{eq:app-h-transformation}
    \\
    q'_{\ulalpha\,\ulbeta}
    =&
    q_{\ulalpha\,\ulbeta}
    +
    \mathcal{L}_{\xi}h_{\ulalpha\,\ulbeta}
    +
    \frac{1}{2}\mathcal{L}_{\xi}^{\,2}\eta_{\ulalpha\,\ulbeta}
    +
    2\sigma h_{\ulalpha\,\ulbeta}
    +
    2\sigma\mathcal{L}_{\xi}\eta_{\ulalpha\,\ulbeta}
    +
    2\sigma^2\eta_{\ulalpha\,\ulbeta}\,.
\label{eq:app-q-transformation}
\end{align}
Equation~\eqref{eq:app-q-transformation} does not select a particular $q_{\ulalpha\,\ulbeta}$. It determines $q'_{\ulalpha\,\ulbeta}$ once the original metric family and the transformation parameters have been specified. In particular, even if $q_{\ulalpha\,\ulbeta}=0$ in one gauge, its transformed value is generally nonzero.
Transforming $h_{\ulalpha\,\ulbeta}$ while imposing $q'_{\ulalpha\,\ulbeta}=0$ therefore defines a different second-order path rather than the gauge transform of the original one.

For transformations compatible with the fixed global identifications, and in the absence of a Weyl anomaly, the Ward identities imply that the renormalized free energy is invariant under the combined diffeomorphism and Weyl transformation,
\begin{equation}
    F[\gamma'(\epsilon)]
    =
    F[\gamma(\epsilon)]\,.
\label{eq:app-exact-invariance}
\end{equation}
Expanding this identity to second order in $\epsilon$ yields
\begin{equation}
    F^{(2)}[h',q']
    =
    F^{(2)}[h,q]\,.
\label{eq:app-F2-invariance}
\end{equation}
Using the decomposition~\eqref{eq:app-F2-split}, Eq~\eqref{eq:app-F2-invariance} becomes
\begin{equation}
    \left(
    F^{(2)}_{\rm con,1}[h']
    -
    F^{(2)}_{\rm con,1}[h]
    \right)
    +
    \left(
    F^{(2)}_{\rm non-con}[h']
    -
    F^{(2)}_{\rm non-con}[h]
    \right)
    =
    -
    \left(
    F^{(2)}_{\rm con,2}[q']
    -
    F^{(2)}_{\rm con,2}[q]
    \right)\,.
\label{eq:app-F2-cancellation-general}
\end{equation}
Thus, the contribution quadratic in the first-order source need not be gauge invariant separately. Its variation is canceled by the term involving the second-order source.

Gauge invariance therefore applies to the complete coefficient $F^{(2)}[h,q]$, provided that $h_{\ulalpha\,\ulbeta}$ and $q_{\ulalpha\,\ulbeta}$ are transformed consistently according to Eqs.~\eqref{eq:app-h-transformation} and \eqref{eq:app-q-transformation}.

%%%%%%%%%%%%%%%%%%%%%%%%%%%%%%%%%%%
\subsection{Residual gauge invariance in the case \texorpdfstring{$n=3$}{n=3}}

We now specialize the previous result to the residual gauge transformation used in the main text. 
Recall that in $n=3$ only $\olh_{tt}$, $\olh_{yy}$ and $\olh_{ty}$ are non-vanishing in our chosen gauge, and that the residual gauge freedom acts as
\begin{equation}
    \olh_{tt}' = \olh_{tt}+c\,,
    \qquad
    \olh_{yy}' = \olh_{yy}-c\,,
    \qquad
    \olh_{ty}' = \olh_{ty}\,.
\label{eq:app-residual-transformation}
\end{equation}
Consequently, the combinations used in the black brane and soliton setups,
\begin{equation}
    \olH_{b}=\olh_{tt}+\olh_{yy}\,,
    \qquad
    \olH_{s}=-\olh_{tt}-\olh_{yy}\,,
\label{eq:app-H-definitions}
\end{equation}
are gauge invariant.

At the boundary, Eq.~\eqref{eq:app-residual-transformation} is generated by the follwing diffeomorphism combined with a Weyl transformation:
\begin{equation}
    \xi^{\ulalpha}=(0,\xi^z(z),0)\,,
    \qquad
    \xi^{z}(z)
    =
    \frac{c}{2k}\sin(kz)\,,
    \qquad
    \sigma(z)
    =
    -\frac{c}{2}\cos(kz)\,.
\label{eq:app-xi-sigma}
\end{equation}
For $\eta_{\ulalpha\,\ulbeta}=\operatorname{diag}(-1,1,1)$, this indeed gives, as desired,
\begin{equation}
    \delta h_{tt}=c \cos(kz)\,,
    \qquad
    \delta h_{yy}=-c \cos(kz)\,,
    \qquad
    \delta h_{zz}=0\,,
    \qquad
    \delta h_{ty}=0\,,
\label{eq:app-required-boundary-transformation}
\end{equation}
and thus the transformation preserves the gauge condition $\olh_{zz}=0$.
Although $\xi^z$ and $\sigma$ are related here by the requirement that $h_{zz}=0$ is preserved, they represent distinct parts of the transformation. The Weyl term generates the required shifts of $\olh_{tt}$ and $\olh_{yy}$, while the $z$-diffeomorphism cancels the accompanying variation of $\olh_{zz}$.

Here is the explicit derivation of~\eqref{eq:app-xi-sigma}. The combined action of the static diffeomorphism together with the Weyl transformation of parameter $\sigma(x)$ gives, using~\eqref{eq:app-combined-transformation},
\begin{align}
    \delta_{\xi,\sigma}\eta_{tt}
    &=-2\sigma\,,
    \\
    \delta_{\xi,\sigma}\eta_{yy}
    &=2\sigma\,,
    \\
    \delta_{\xi,\sigma}\eta_{zz}
    &=2\partial_z\xi^z + 2\sigma\,.
\end{align}
Matching the $tt$ component in
Eq.~\eqref{eq:app-residual-transformation} (upon stripping off its harmonic dependence in $z$ to go from unbarred components to barred ones) fixes
\begin{equation}
    \sigma(z)
    =
    -\frac{c}{2}\cos(kz)\,.
\end{equation}
The $yy$ component then has the required variation automatically. Preserving the gauge condition $\olh_{zz}=0$ further requires
\begin{equation}
    \partial_z\xi^z + \sigma=0\,,
\end{equation}
and therefore
\begin{equation}
    \xi^z(z)
    =
    \frac{c}{2k}\sin(kz)\,,
\end{equation}
up to an irrelevant constant translation, thus reproducing~\eqref{eq:app-xi-sigma}.

Using Eq.~\eqref{eq:app-q-transformation} and extracting the homogeneous Fourier components, one obtains
\begin{align}
    \olq_{tt}'-\olq_{tt}
    &=
    -\frac{3}{4}\olh_{tt}c-\frac{1}{4}c^2\,,
\label{eq:app-dq-tt}
    \\
    \olq_{yy}'-\olq_{yy}
    &=
    -\frac{3}{4}\olh_{yy}c+\frac{1}{4}c^2\,,
\label{eq:app-dq-yy}
    \\
    \olq_{ty}'-\olq_{ty}
    &=
    -\frac{3}{4}\olh_{ty}c\,,
\label{eq:app-dq-ty}
    \\
    \olq_{zz}'-\olq_{zz}
    &=
    -\frac{1}{8}c^2\,.
\label{eq:app-dq-xx}
\end{align}
Hence, one finds that, while $\olh_{zz}=0$ is preserved at first order, the finite transformation generates a homogeneous $\olq_{zz}$ at second order. Any additional second-order gauge transformation used to remove it must respect the global identifications and generally also modifies the remaining components of $\olq_{\ulalpha\,\ulbeta}$.

An arbitrary physical second-order source cannot generally be removed by a gauge transformation. Setting all $\olq_{\ulalpha\,\ulbeta}$ to zero after transforming $\olh_{\ulalpha\,\ulbeta}$ would usually select a different perturbed metric family. A family prescribed to be linear in $\epsilon$ is one possible choice, but not a universal gauge representative.

Let us now verify explicitly the residual gauge-invariance of the expression we obtained for the quadratic corrections to the free energy density of the AdS$_4$ soliton and black brane. For convenience, we reproduce here the result found in~\eqref{eq:quadFsoliton} for the soliton,
\begin{equation}
    \F^{(2)}_s(\olh,\olq;\mu_s)
    =
    -\frac{L R^2}{256 \pi G}
    \left\{
        \mu_s\left(B_s+8Q_s\right)
        +
        \frac{3\lambda_0^{\,s}}{R^3}\,\olH_s^{\,2}
        -
        \frac{12\lambda_1^{\,s}}{R^3}\,\olh_{ty}^2
    \right\}\,.
\label{eq:app-soliton-complete}
\end{equation}
Under the residual transformation~\eqref{eq:app-residual-transformation}, and upon using~\eqref{eq:app-dq-tt} and~\eqref{eq:app-dq-yy}, one finds
\begin{align}
    \delta B_s
    &=
    -3c(2\olh_{tt}+4\olh_{yy}-c)\,,
\label{eq:app-dBs}
    \\
    \delta Q_s
    &=
    \frac{3}{8}c(2\olh_{tt}+4\olh_{yy}-c)\,.
\label{eq:app-soliton-dq-combination}
\end{align}
Consequently,
\begin{equation}
    \delta\!\left(B_s+8Q_s\right)
    =
    -3c(2\olh_{tt}+4\olh_{yy}-c)
    +
    3c(2\olh_{tt}+4\olh_{yy}-c)
    =
    0\,.
\label{eq:app-soliton-cancellation}
\end{equation}
Since $\olH_s$ and $\olh_{ty}$ are separately invariant, the complete second-order result satisfies
\begin{equation}
    \F^{(2)}_s(\olh',\olq';\mu_s)
    =
    \F^{(2)}_s(\olh,\olq;\mu_s)\,.
\label{eq:app-soliton-invariance}
\end{equation}

The residual gauge invariance can also be checked in the case of the AdS$_4$ black brane, for which the quadratic correction to the free energy density found in equation~\eqref{eq:quadFbrane} was
\begin{equation}
    \F^{(2)}_b(\olh,\olq;\mu_b)
    =
    -\frac{L R^2}{256 \pi G}
    \left\{
        \mu_b\left(B_b+8Q_b\right)
        +
        \frac{3\lambda_0^{\,b}}{R^3}\,\olH_b^{\,2}
        -
        \frac{12\lambda_1^{\,b}}{R^3}\,\olh_{ty}^2
    \right\}\,.
\label{eq:app-brane-complete}
\end{equation}
In this case we have
\begin{align}
    \delta B_b
    &=
    3c(4\olh_{tt}+2\olh_{yy}+c)\,,
\label{eq:app-dBb}
    \\
    \delta Q_b
    &=
    -\frac{3}{8}c(4\olh_{tt}+2\olh_{yy}+c)\,,
\label{eq:app-brane-dq-combination}
\end{align}
and hence,
\begin{equation}
    \delta\!\left(B_b+8Q_b\right)
    =
    3c(4\olh_{tt}+2\olh_{yy}+c)
    -
    3c(4\olh_{tt}+2\olh_{yy}+c)
    =
    0\,.
\label{eq:app-brane-cancellation}
\end{equation}
Since $\olH_b$ and $\olh_{ty}$ are separately invariant, the complete second-order result satisfies
\begin{equation}
    \F^{(2)}_b(\olh',\olq';\mu_b)
    =
    \F^{(2)}_b(\olh,\olq;\mu_b)\,.
\label{eq:app-brane-invariance}
\end{equation}

Combining the previous results, we conclude that the difference in second-order variations of the free energy densities, 
\begin{equation}
    \Delta\F^{(2)}(\olh,\olq)
    = \F_b^{(2)}(\olh,\olq;\mu_b) - \F_s^{(2)}(\olh,\olq;\mu_s)\,,
\end{equation}
is indeed a gauge invariant quantity.

\end{document}